\documentclass{my_article_class}
\usepackage{tikz}
\usetikzlibrary{patterns,arrows.meta}
\definecolor{sumtrue}{RGB}{0,90,200}
\colorlet{sumlight}{sumtrue!22}
\definecolor{sumfalse}{RGB}{235,140,30}
\colorlet{sumopen}{black!12}

\DeclareMathOperator{\Tr}{Tr}
\DeclareMathOperator{\ReOp}{Re}
\DeclarePairedDelimiter{\norm}{\lVert}{\rVert}
\DeclarePairedDelimiter{\abs}{\lvert}{\rvert}
\newcommand{\opnorm}[1]{\norm{#1}_{\mathrm{op}}}
\newcommand{\ket}[1]{\lvert #1\rangle}
\newcommand{\bra}[1]{\langle #1\rvert}
\newcommand{\expect}[1]{\langle #1\rangle}
\newcommand{\Id}{\mathbb{I}}
\newcommand{\bits}{\{0,1\}}
\newcommand{\cH}{\mathcal H}
\newcommand{\cK}{\mathcal K}
\newcommand{\pauli}{\mathcal P}
\newcommand{\Prob}{\mathbb P}
\newcommand{\ind}[1]{\mathbf{1}_{\{#1\}}}
\newcommand{\ie}{\mathrm{i}}
\newcommand{\hzh}{\mathrm{HZH}}
\newcommand{\hzall}{\cK_{\hzh,\mathrm{all}}^{(n)}}
\newcommand{\hzw}{\cK_{\hzh,w}^{(n)}}
\newcommand{\realkeys}{\cK_{\mathrm{real}}^{(n)}}
\newcommand{\allkeys}{\cK_{\mathrm{all}}^{(n)}}
\newcommand{\restkeys}{\cK_{XY}^{(n)}}
\newcommand{\A}{\text{\normalfont\sffamily A}}
\newcommand{\B}{\text{\normalfont\sffamily B}}
\newcommand{\C}{\text{\normalfont\sffamily C}}
\newcommand{\D}{\text{\normalfont\sffamily D}}
\newcommand{\E}{\text{\normalfont\sffamily E}}
\newcommand{\F}{\text{\normalfont\sffamily F}}
\newcommand{\R}{\text{\normalfont\sffamily R}}
\newcommand{\T}{\text{\normalfont\sffamily T}}
\renewcommand{\H}{\text{\normalfont\sffamily H}}
\renewcommand{\S}{\text{\normalfont\sffamily S}}
\renewcommand{\leq}{\leqslant}
\renewcommand{\geq}{\geqslant}
\renewcommand{\preceq}{\preccurlyeq}
\renewcommand{\succeq}{\succcurlyeq}

\title{\bfseries\fontsize{20}{25}\selectfont
  The Anticommuting Candidate for Unclonable Encryption Is Insecure}
\author{Pierre Botteron\thanks{\href{mailto:pierre.botteron@math.cnrs.fr}{pierre.botteron@math.cnrs.fr}}}
\affil{Univ.\ Grenoble Alpes, CNRS, Grenoble INP, LIG}
\date{}
\hypersetup{
  pdftitle={The Anticommuting Candidate for Unclonable Encryption Is Insecure},
  pdfauthor={Pierre Botteron},
  pdfsubject={Unclonable encryption and monogamy-of-entanglement games}
}

\begin{document}
\maketitle

\begin{abstract}
In an unclonable bit scheme, Alice encrypts a bit and sends the quantum ciphertext to a Pirate. The Pirate splits it between Bob and Charlie, who can no longer communicate. Once they learn the key, what is the probability that they both recover the bit? In the candidate of Botteron, Broadbent, Culf, Nechita, Pellegrini, and Rochette, the \(K\) keys specify pairwise anticommuting observables. The optimal winning probability was conjectured to be \(1/2+1/(2\sqrt K)\), which was proved for \(2\leq K\leq7\) and supported numerically for \(2\leq K\leq40\).

In this work, we extend the proof of the conjecture to \(2\leq K\leq76\) with exact sum-of-squares certificates but, surprisingly, refute it for every \(K\geq205\). 
More specifically, we construct a single splitting channel with which Bob and Charlie win with constant probability \(17/32=0.53125\) on every key and each plaintext, whatever the number~\(K\) of keys. It follows that the anticommuting candidate is not even weakly unclonable-indistinguishable secure. This channel beats the conjectured value for \(K\geq257\), and a second attack covers \(205\leq K\leq256\). We also prove that the optimal winning probability converges to a limit in \([17/32,\,0.543794)\). Finally, we compute the winning probability of our attack on other Pauli Encodings and use a spectral bound of Ragavan to prove strong security for the three efficient candidates proposed by Botteron, Designolle, and Fawzi.
\end{abstract}

\section{Introduction}
\label{sec:introduction}

In the unclonable bit game, Alice encrypts a uniformly random bit and sends the ciphertext to a Pirate. The Pirate splits it between Bob and Charlie. Alice then reveals the key and asks Bob and Charlie to decrypt their shares independently. They win if both recover the bit. A shared random guess wins with probability \(1/2\), so security asks how much the ciphertext can improve their joint success. An \emph{unclonable bit} is a correct and efficient one-bit encryption scheme for which this improvement vanishes as the key length grows. The security is \emph{strong} if it vanishes faster than any inverse polynomial in the key length (see \Cref{sec:preliminaries} for the precise definitions). Broadbent and Lord introduced this question in the study of unclonable quantum encryption \cite{BL20}. Recent works established unconditional security for several one-bit schemes, including efficient protocols based on Pauli eigenstates \cite{BC26,BBC26,Rag26,ARS26}.

In the anticommuting candidate of \cite{BBCNPR26}, a key \(i\in[K]\) specifies a Hermitian unitary \(G_i\), and all distinct pairs anticommute. Alice encrypts the bit \(x\) by choosing the maximally mixed state on the \((-1)^x\)-eigenspace of \(G_i\). The construction was motivated by the incompatibility of the key measurements. Indeed, the simple strategy of measuring the normalized sum \(K^{-1/2}\sum_i G_i\) and distributing the outcome gives winning probability \(1/2+1/(2\sqrt K)\). Conjecture~1 of \cite{BBCNPR26}, recalled in \Cref{sec:anticommuting}, asserts that this strategy is optimal. This would give strong security, since \(1/(2\sqrt K)\) is exponentially small in the key length \(\lceil\log_2K\rceil\). The construction itself is inefficient in this parameter, as it requires at least \(\lfloor K/2\rfloor\) qubits. The evidence for this conjecture was strong. It was proved for \(K\leq 7\) with sum-of-squares decompositions, and semidefinite relaxations from the NPA hierarchy \cite{NPA07,NPA08,PNA10} confirmed it numerically up to \(K=17\) in \cite{BBCNPR26} and \(K=40\) in \cite[Sec.~5.4]{BDF26}. The asymptotic upper bounds on the winning probability were \(5/8\), proved in \cite{BBCNPR26}, and approximately \(0.5556\), obtained numerically in \cite[Sec.~5.4]{BDF26}.

\subsection{Main Result}
\label{sec:main-result}

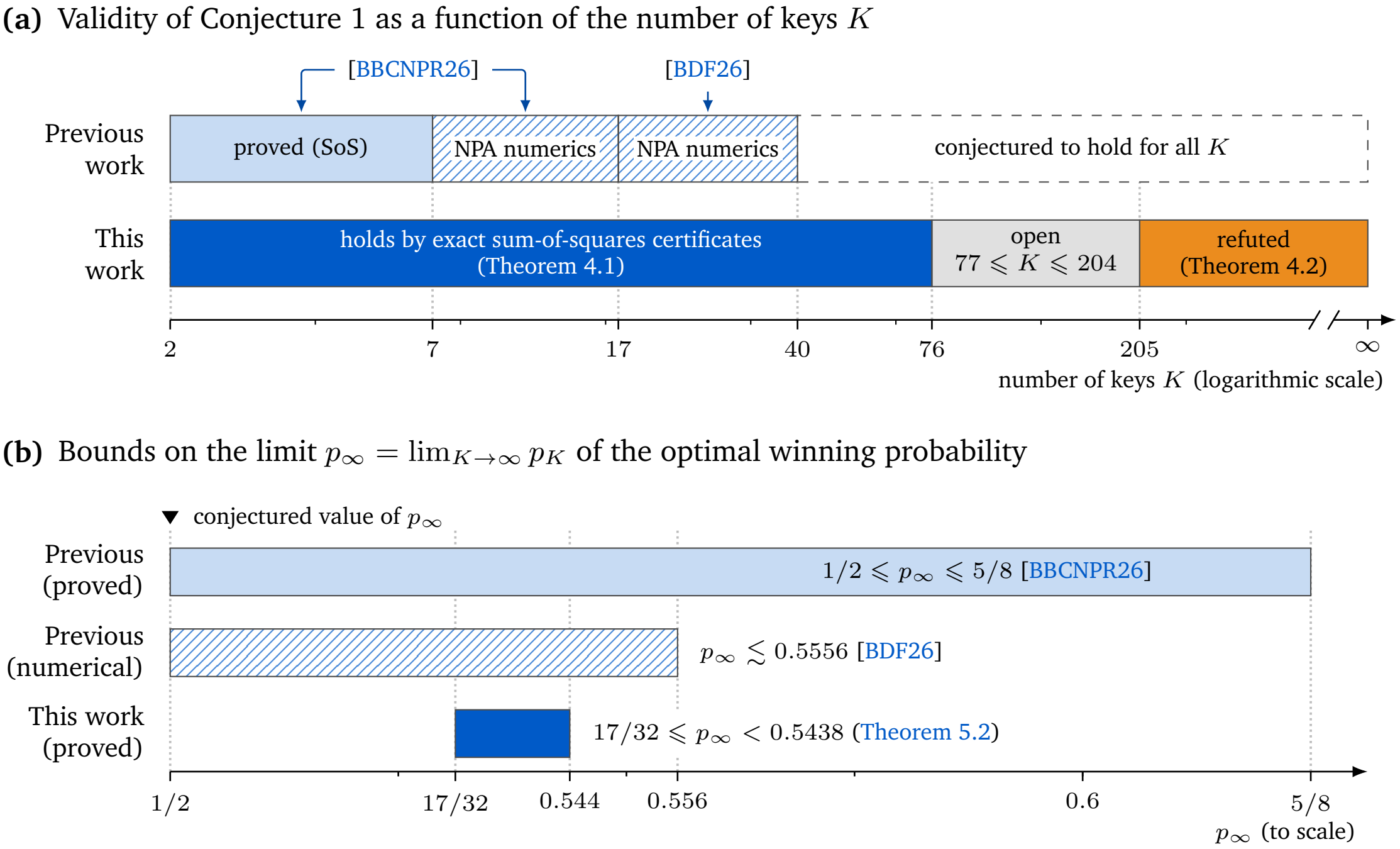
\begin{figure}[t]
\centering
\begin{tikzpicture}[
  font=\scriptsize,
  bar/.style={draw=black!70, line width=0.4pt},
  rowlab/.style={font=\footnotesize, anchor=east, align=right},
  ptitle/.style={font=\small, anchor=west},
  plabel/.style={font=\small\bfseries, anchor=west},
  tick/.style={draw=black, line width=0.5pt},
  guide/.style={draw=black!25, line width=0.7pt, densely dotted},
  onhatch/.style={fill=white, inner sep=1pt},
  citearrow/.style={draw=sumtrue!80!black, line width=0.5pt, rounded corners=1.2pt, -{Latex[length=1.3mm, width=1.1mm]}},
]

\node[plabel] at (-1.9,3.5) {(a)};
\node[ptitle] at (-1.3,3.5) {Validity of Conjecture~1 as a function of the number of keys \(K\)};

\foreach \x in {0.005,2.760,4.715,6.600,8.014,10.2} \draw[guide] (\x,0.35) -- (\x,1.8);

\node[rowlab] at (-0.15,2.15) {Previous\\work};
\fill[sumlight] (0,1.8) rectangle (2.760,2.5);
\fill[pattern=north east lines, pattern color=sumtrue!70] (2.760,1.8) rectangle (6.600,2.5);
\draw[bar] (0,1.8) rectangle (2.760,2.5);
\draw[bar] (2.760,1.8) rectangle (4.715,2.5);
\draw[bar] (4.715,1.8) rectangle (6.600,2.5);
\draw[bar, dashed] (6.600,1.8) rectangle (12.6,2.5);
\node at (1.380,2.15) {proved (SoS)};
\node[onhatch] at (3.737,2.15) {NPA numerics};
\node[onhatch] at (5.657,2.15) {NPA numerics};
\node at (9.6,2.15) {conjectured to hold for all \(K\)};
\node (bbc) at (2.559,2.98) {\cite{BBCNPR26}};
\node (bdf) at (5.657,2.98) {\cite{BDF26}};
\draw[citearrow] (bbc.west) -| (1.380,2.53);
\draw[citearrow] (bbc.east) -| (3.737,2.53);
\draw[citearrow] (bdf.south) -- (5.657,2.53);

\node[rowlab] at (-0.15,1.05) {This\\work};
\fill[sumtrue] (0,0.7) rectangle (8.014,1.4);
\fill[sumopen] (8.014,0.7) rectangle (10.2,1.4);
\fill[sumfalse] (10.2,0.7) rectangle (12.6,1.4);
\draw[bar] (0,0.7) rectangle (8.014,1.4);
\draw[bar] (8.014,0.7) rectangle (10.2,1.4);
\draw[bar] (10.2,0.7) rectangle (12.6,1.4);
\node[text=white, align=center] at (4.007,1.05) {holds by exact sum-of-squares certificates\\(\textcolor{white}{\hypersetup{linkcolor=white}\Cref{thm:validity}})};
\node[align=center] at (9.107,1.05) {open\\\(77\leq K\leq204\)};
\node[align=center] at (11.4,1.05) {refuted\\(\hypersetup{linkcolor=black}\Cref{thm:finiteattack})};

\draw[tick] (0,0.35) -- (12.04,0.35);
\draw[tick, -{Latex[length=1.6mm]}] (12.24,0.35) -- (12.9,0.35);
\draw[tick] (11.98,0.25) -- (12.10,0.45);
\draw[tick] (12.18,0.25) -- (12.30,0.45);
\foreach \x in {1.527,3.054,4.581,6.108,7.635,9.162,10.689}
  \draw[tick, line width=0.4pt] (\x,0.35) -- (\x,0.30);
\foreach \x/\k in {0/2,2.760/7,4.715/17,6.600/40,8.014/76,10.2/205}
  \draw[tick] (\x,0.35) -- (\x,0.25) node[below] {\(\k\)};
\draw[tick] (12.6,0.35) -- (12.6,0.25) node[below] {\(\infty\)};
\node[anchor=north east] at (12.9,-0.05) {number of keys \(K\) (logarithmic scale)};

\begin{scope}[yshift=-4.75cm]
\node[plabel] at (-1.9,3.7) {(b)};
\node[ptitle] at (-1.3,3.7) {Bounds on the limit \(p_\infty=\lim_{K\to\infty}p_K\) of the optimal winning probability};

\foreach \x in {0,3.0,4.204,5.338,12.0} \draw[guide] (\x,0.35) -- (\x,2.9);

\fill (0,2.95) -- (-0.09,3.09) -- (0.09,3.09) -- cycle;
\node[anchor=west] at (0.12,3.02) {conjectured value of $p_\infty$};

\node[rowlab] at (-0.15,2.45) {Previous\\(proved)};
\fill[sumlight] (0,2.2) rectangle (12.0,2.7);
\draw[bar] (0,2.2) rectangle (12.0,2.7);
\node at (8.6,2.45) {\(1/2\leq p_\infty\leq5/8\) \cite{BBCNPR26}};

\node[rowlab] at (-0.15,1.6) {Previous\\(numerical)};
\fill[fill=white] (0,1.35) rectangle (5.338,1.85);
\fill[pattern=north east lines, pattern color=sumtrue!70] (0,1.35) rectangle (5.338,1.85);
\draw[bar] (0,1.35) rectangle (5.338,1.85);
\node[anchor=west] at (5.45,1.6) {\(p_\infty\lesssim0.5556\) \cite{BDF26}};

\node[rowlab] at (-0.15,0.75) {This work\\(proved)};
\fill[sumtrue] (3.0,0.5) rectangle (4.204,1.0);
\draw[bar] (3.0,0.5) rectangle (4.204,1.0);
\node[anchor=west, fill=white] at (4.32,0.75) {\(17/32\leq p_\infty<0.5438\) (\Cref{thm:limits})};

\draw[tick, -{Latex[length=1.6mm]}] (0,0.35) -- (12.6,0.35);
\foreach \x in {2.4,4.8,7.2,9.6} \draw[tick] (\x,0.35) -- (\x,0.3);
\foreach \x/\lab in {0/{1/2},3.0/{17/32},4.204/{0.544},5.338/{0.556},9.6/{0.6},12.0/{5/8}}
  \draw[tick] (\x,0.35) -- (\x,0.25) node[below] {\(\lab\)};
\node[anchor=north east] at (12.6,-0.05) {\(p_\infty\) (to scale)};
\end{scope}
\end{tikzpicture}
\caption{Results on the anticommuting candidate before and after this work. (a) Values of \(K\) for which Conjecture~1 of \cite{BBCNPR26}, equivalently \(p_K=1/2+1/(2\sqrt K)\), is proved, supported numerically, or refuted. The horizontal axis is logarithmic, with unlabeled ticks at the powers of two and a break before \(\infty\). (b) Known bounds on the limit \(p_\infty\). The numerical bound of \cite{BDF26} comes from a semidefinite relaxation and is not certified. Our lower bound \(17/32\) is achieved by the attack of \Cref{thm:attack}, and our upper bound is certified in exact arithmetic.}
\label{fig:summary}
\end{figure}

Our main result is that, contrary to Conjecture~1 of \cite{BBCNPR26}, the anticommuting candidate is insecure:

\begin{result}[Insecurity of the Anticommuting Candidate, Informal Version of \Cref{thm:attack} and \Cref{cor:conjecture}]
\label{res:attack}
For each anticommuting family there is a single Pirate channel, independent of \(i\) and \(x\), for which Bob and Charlie both decrypt correctly with probability \(17/32\approx0.531\) on every key and each bit, whatever the number \(K\) of keys. The same construction gives a counterexample to Conjecture~1 of \cite{BBCNPR26} for every \(K\geq257\).
\end{result}

The advantage \(1/32\) over a random guess does not decay with \(K\), so the anticommuting candidate is not even weakly unclonable-indistinguishable secure. \Cref{sec:how-attack} explains what the Pirate, Bob, and Charlie do.

Why did the semidefinite relaxations give such convincing numerical evidence for the conjecture? Our attack wins with probability \(17/32\), whereas measuring the normalized sum already gives at least \(17/32\) for \(K\leq256\). In fact, we show that this simple measurement is optimal well beyond the range of the previous numerical tests:

\begin{result}[The First Failure of the Conjecture, Informal Version of \Cref{thm:validity,thm:finiteattack}]
\label{res:validity}
Conjecture~1 of \cite{BBCNPR26} holds for \(K\leq76\) and fails for every \(K\geq205\). In particular, if \(K^*\) denotes the smallest number of keys for which it fails, then:
\[
  76\,<\,K^*\,\leq\,205\,.
\]
\end{result}

The lower bound on \(K^*\) follows from exact sum-of-squares certificates. For the upper bound we modify the auxiliary state and the measurements of \Cref{res:attack}. Each player can now use registers associated with the other keys. This improves the winning probability at \(K=205\) to more than \(0.5349326\), whereas the conjectured value is less than \(0.534922\). The proof of \Cref{res:attack} is independent of these computer-assisted results.

\begin{result}[The Asymptotic Value, Informal Version of \Cref{prop:monotonic} and \Cref{thm:limits}]
\label{res:limit}
The optimal winning probability \(p_K\) is the same for all anticommuting families of size \(K\), and equals the value of the associated monogamy-of-entanglement game. It is nonincreasing in \(K\), and its limit satisfies \(17/32\leq p_\infty<0.5437938734\).
\end{result}

The upper bound is certified in exact arithmetic by a single certificate that holds uniformly in \(K\). It improves on the analytic bound \(5/8\) of \cite{BBCNPR26} and on the numerical bound \(\approx0.5556\) of \cite{BDF26}.

\subsection{How the Attack Works}
\label{sec:how-attack}

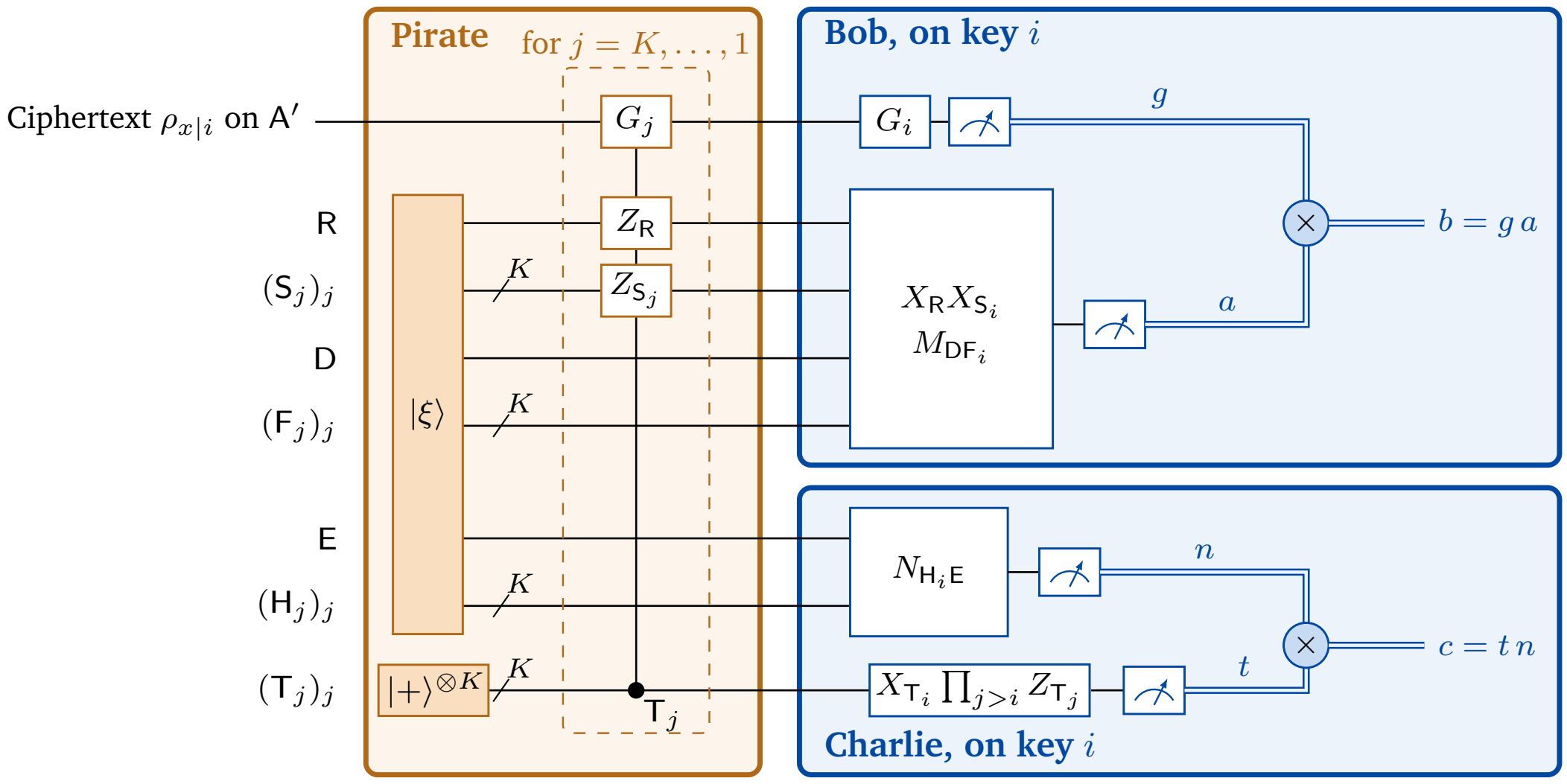
\begin{figure}[t]
\centering
\begin{tikzpicture}[
  font=\footnotesize,
  qw/.style={line width=0.5pt},
  cw/.style={draw=bobline, double=bobfill, double distance=0.83pt, line width=0.48pt},
  pgate/.style={draw=pirline, line width=0.55pt, fill=white, minimum height=0.46cm,
                minimum width=0.62cm, inner sep=1.5pt},
  mgate/.style={draw=bobline, line width=0.55pt, fill=white, minimum height=0.46cm,
                minimum width=0.62cm, inner sep=1.5pt},
  prep/.style={draw=pirline, line width=0.55pt, fill=pirprep},
  ctrl/.style={circle, fill, inner sep=0pt, minimum size=4.2pt},
  pirate/.style={draw=pirline, line width=1.3pt, rounded corners=3pt, fill=pirfill},
  receiver/.style={draw=bobline, line width=1.3pt, rounded corners=3pt, fill=bobfill},
  ptitle/.style={font=\small\bfseries, anchor=west},
  reg/.style={anchor=east},
  prod/.style={draw=bobline, line width=0.55pt, circle, fill=sumlight, inner sep=0.5pt,
               minimum size=0.4cm},
  meter/.pic={
    \draw[line width=0.55pt, draw=bobline, fill=white] (-0.27,-0.21) rectangle (0.27,0.21);
    \draw[line width=0.45pt, draw=bobline] (-0.17,-0.09) arc (150:30:0.196);
    \draw[line width=0.45pt, draw=bobline, -{Latex[length=0.9mm]}] (0,-0.13) -- (0.12,0.11);
  },
]
\colorlet{pirline}{sumfalse!75!black}
\colorlet{pirfill}{sumfalse!9}
\colorlet{pirprep}{sumfalse!28}
\colorlet{bobline}{sumtrue!80!black}
\colorlet{bobfill}{sumtrue!7}
\def\yA{0}\def\yR{-0.9}\def\yS{-1.5}\def\yD{-2.1}\def\yF{-2.7}
\def\yE{-3.7}\def\yH{-4.3}\def\yT{-5.05}

\draw[pirate] (1.75,1.0) rectangle (5.25,-5.8);
\node[ptitle, text=pirline] at (1.85,0.78) {Pirate};
\draw[receiver] (5.6,1.0) rectangle (12.35,-3.05);
\node[ptitle, text=bobline] at (5.7,0.78) {Bob, on key \(i\)};
\draw[receiver] (5.6,-3.25) rectangle (12.35,-5.8);
\node[ptitle, text=bobline] at (5.7,-5.55) {Charlie, on key \(i\)};

\node[reg] at (1.3,\yA) {Ciphertext \(\rho_{x|i}\) on \(\A'\)};
\node[reg] at (1.62,\yR) {\(\R\)};
\node[reg] at (1.62,\yS) {\((\S_j)_j\)};
\node[reg] at (1.62,\yD) {\(\D\)};
\node[reg] at (1.62,\yF) {\((\F_j)_j\)};
\node[reg] at (1.62,\yE) {\(\E\)};
\node[reg] at (1.62,\yH) {\((\H_j)_j\)};
\node[reg] at (1.62,\yT) {\((\T_j)_j\)};

\draw[qw] (1.3,\yA) -- (6.45,\yA);
\foreach \y in {\yR,\yS,\yD,\yF} \draw[qw] (2.6,\y) -- (6.05,\y);
\foreach \y in {\yE,\yH} \draw[qw] (2.6,\y) -- (6.05,\y);
\draw[qw] (2.75,\yT) -- (6.3,\yT);
\foreach \y in {\yS,\yF,\yH,\yT} {
  \draw[line width=0.4pt] (2.88,\y-0.1) -- (3.02,\y+0.1);
  \node[font=\scriptsize] at (3.12,\y+0.2) {\(K\)};
}

\node[prep, minimum width=0.62cm, inner sep=0pt,
      minimum height={(\yR-\yH)*1cm+0.5cm}] at (2.3,{(\yR+\yH)/2}) {\(\ket{\xi}\)};
\node[prep, inner sep=2pt] at (2.35,\yT) {\(\ket{+}^{\otimes K}\)\!};

\draw[draw=pirline, line width=0.45pt, dashed, rounded corners=2pt] (3.5,0.48) rectangle (4.8,\yT-0.38);
\node[text=pirline] at (4.15,0.68) {for \(j=K,\ldots,1\)};
\draw[qw] (4.15,\yT) -- (4.15,\yA);
\node[ctrl] at (4.15,\yT) {};
\node[anchor=north west, inner sep=1pt] at (4.17,\yT-0.04) {\(\T_j\)};
\node[pgate] at (4.15,\yA) {\(G_j\)};
\node[pgate] at (4.15,\yR) {\(Z_{\R}\)};
\node[pgate] at (4.15,\yS) {\(Z_{\S_j}\)};

\draw[qw] (6.45,\yA) -- (7.2,\yA);
\node[mgate] at (6.45,\yA) {\(G_i\)};
\pic at (7.2,\yA) {meter};
\draw[draw=bobline, line width=0.55pt, fill=white] (6.05,\yR+0.3) rectangle (7.85,\yF-0.2);
\node[align=center] at (6.95,{(\yR+\yF)/2}) {\(X_{\R}X_{\S_i}\)\\[2pt]\(M_{\D\F_i}\)};
\draw[qw] (7.85,{(\yR+\yF)/2}) -- (8.13,{(\yR+\yF)/2});
\pic at (8.4,{(\yR+\yF)/2}) {meter};
\draw[cw] (7.47,\yA) -- (10.1,\yA) -- (10.1,\yR+0.2);
\draw[cw] (8.67,{(\yR+\yF)/2}) -- (10.1,{(\yR+\yF)/2}) -- (10.1,\yR-0.2);
\node[prod] at (10.1,\yR) {\(\times\)};
\node[anchor=south, text=bobline] at (8.8,\yA) {\(g\)};
\node[anchor=south, text=bobline] at (9.4,{(\yR+\yF)/2}) {\(a\)};
\draw[cw] (10.3,\yR) -- (11.15,\yR);
\node[anchor=west, text=bobline] at (11.15,\yR) {\(b=g\,a\)};

\draw[draw=bobline, line width=0.55pt, fill=white] (6.05,\yE+0.27) rectangle (7.45,\yH-0.27);
\node at (6.75,{(\yE+\yH)/2}) {\(N_{\H_i\E}\)};
\draw[qw] (7.45,{(\yE+\yH)/2}) -- (7.73,{(\yE+\yH)/2});
\pic at (8.0,{(\yE+\yH)/2}) {meter};
\node[mgate] at (7.2,\yT) {\(X_{\T_i}\prod_{j>i}Z_{\T_j}\)};
\draw[qw] (8.19,\yT) -- (8.48,\yT);
\pic at (8.75,\yT) {meter};
\draw[cw] (8.27,{(\yE+\yH)/2}) -- (10.1,{(\yE+\yH)/2}) -- (10.1,-4.45);
\draw[cw] (9.02,\yT) -- (10.1,\yT) -- (10.1,-4.85);
\node[prod] at (10.1,-4.65) {\(\times\)};
\node[anchor=south, text=bobline] at (9.2,{(\yE+\yH)/2}) {\(n\)};
\node[anchor=south, text=bobline] at (9.55,\yT) {\(t\)};
\draw[cw] (10.3,-4.65) -- (11.15,-4.65);
\node[anchor=west, text=bobline] at (11.15,-4.65) {\(c=t\,n\)};
\end{tikzpicture}
\caption{The attack of \Cref{thm:attack}. Single lines are quantum registers, lines marked \(K\) carry one register per key, and double lines carry signs. The Pirate's operations, in orange, do not depend on the key \(i\) or on the plaintext \(x\). The auxiliary state is \(\ket\xi=\ket p_{\R\D\E}\otimes\bigotimes_j\ket q_{\S_j\F_j\H_j}\), with \(\ket p,\ket q\) and the reflections \(M,N\) given in \Cref{app:local-calculation}. Bob and Charlie, in blue, output \(b=g\,a\) and \(c=t\,n\). As explained in \Cref{sec:how-attack}, \(b=s\,d\) and \(c=s\,\ell\), where \(s=(-1)^x\) and \(d,\ell\) are the outcomes of the commuting reflections \(X_{\R}X_{\S_i}M_{\D\F_i}\) and \(Z_{\R}Z_{\S_i}N_{\H_i\E}\) on \(\ket\xi\). Both players are correct with probability \(17/32\).}
\label{fig:attack}
\end{figure}

We depict the attack in \Cref{fig:attack}. None of the Pirate's operations depends on the key~\(i\) or on the plaintext~\(x\).

\paragraph{The Pirate.} The Pirate prepares \(K\) label qubits \(\T_1,\ldots,\T_K\) in the state \(\ket+\), together with a fixed auxiliary state \(\ket\xi\). For \(j=K,\ldots,1\), controlled on \(\T_j\), he applies \(G_j\) to the ciphertext and \(Z_{\R}Z_{\S_j}\) to two auxiliary qubits, where \(\R\) is common to all keys and \(\S_j\) belongs to key \(j\). He sends the ciphertext and the auxiliary registers \(\R,\D,\S_j,\F_j\) to Bob, and the label qubits and the auxiliary registers \(\E,\H_j\) to Charlie.

\paragraph{Bob and Charlie.} On key \(i\), Bob measures the key observable \(G_i\) on the ciphertext and the auxiliary reflection \(X_{\R}X_{\S_i}M_{\D\F_i}\). He outputs the product of the two signs.
As for Charlie, on key \(i\), he measures \(X\) on \(\T_i\), \(Z\) on every \(\T_j\) with \(j>i\), and the auxiliary reflection \(N_{\H_i\E}\). He outputs the product of these signs.

\paragraph{Why both players learn the bit.} The operators \(\tilde\Gamma_i=X_{\T_i}\prod_{j>i}Z_{\T_j}\) are a Jordan--Wigner representation \cite{JW28} of \(K\) anticommuting reflections on the label qubits. The controlled products make \(\tilde\Gamma_i\) act on the Pirate's output as \(G_i\otimes Z_{\R}Z_{\S_i}\) acts on his input. So Charlie reads the plaintext sign \(s=(-1)^x\) on the labels, up to the auxiliary sign of \(Z_{\R}Z_{\S_i}\), without touching the ciphertext. Bob reads \(s\) directly on the ciphertext, but up to the parity of the other labels, since \(G_i\) anticommutes with every factor \(G_j\), \(j\ne i\), of the controlled product. His auxiliary reflection picks up the same parity, because \(X_{\R}X_{\S_i}\) anticommutes with every \(Z_{\R}Z_{\S_j}\), \(j\ne i\), and commutes with \(Z_{\R}Z_{\S_i}\). The two parities cancel. As a result, Bob outputs \(s\,d\) and Charlie outputs \(s\,\ell\), where \(d\) and \(\ell\) are the outcomes of the commuting reflections \(X_{\R}X_{\S_i}M_{\D\F_i}\) and \(Z_{\R}Z_{\S_i}N_{\H_i\E}\) measured on \(\ket\xi\). They win exactly when \(d=\ell=+1\).

\paragraph{Why the winning probability does not depend on \(K\).} If we set \(M=N=\Id\), both auxiliary signs would be \(+1\) on the Bell state \((\ket{00}+\ket{11})/\sqrt2\). However, \(\R\) is common to all keys and cannot be maximally entangled with every \(\S_i\). In \(\ket\xi\), the common registers \(\R,\D,\E\) and the registers \(\S_i,\F_i,\H_i\) of each key are prepared independently, so every key sees the same two-source auxiliary state. Without the side registers \(\D,\E,\F,\H\), the probability that \(d=\ell=+1\) would be the overlap of a product state with a Bell state, which is at most \(1/2\). The side registers let Bob anticipate the \(X\)-parity of \(\R\) and \(\S_i\), and let Charlie anticipate their \(Z\)-parity. This raises the probability that both are correct to \(17/32\) for every key. The exact joint law is:
\[
\begin{array}{c|cc}
 & \text{Charlie correct} & \text{Charlie wrong}\\
\hline
\text{Bob correct} & 17/32 & 1/16\\
\text{Bob wrong}   & 1/16 & 11/32
\end{array}
\]
Each player is correct with probability \(19/32\), and the errors are concentrated on the same trials. When Bob is wrong, Charlie is also wrong with probability \(11/13\). \Cref{sec:attack} turns this description into operator identities, and \Cref{app:local-calculation} gives the auxiliary state and the exact arithmetic.

\subsection{Further Results}

We then turn to other Pauli Encodings, in which the key observables are Pauli strings that do not all anticommute. For such an encoding, write \(c_i\) for the number of keys whose observables commute with that of key \(i\), including \(i\) itself.

\begin{result}[The Attack on Other Pauli Encodings, Informal Version of \Cref{prop:pauli-attack} and \Cref{cor:subset}]
\label{res:comparison}
If the Pirate substitutes the key observables of a Pauli Encoding into the attack, in a uniformly random order, Bob and Charlie win on key \(i\) with probability:
\[
  \frac14+\frac{15}{64\,c_i}+\frac3{64}\,\ind{c_i=1}\,.
\]
This exceeds \(1/2\) only if key \(i\) anticommutes with all other keys. If the Pirate instead restricts the attack to a set of pairwise anticommuting Pauli strings, the winning probability is \(1/2+q/32\), where \(q\) is the probability that the key observable lies in this set up to sign. On the full nonidentity Pauli family of \cite{Rag26,ARS26} and on the first-site restricted family of \cite{AS26} on \(n\geq2\) qubits, the best advantages obtained in this way are \((2n+1)/[32(4^n-1)]\) and \(n/(32\cdot4^{n-1})\), respectively. In contrast, the attack wins with probability \(17/32\) on every family whose keys split into at least two commuting classes that anticommute across classes.
\end{result}

The attack relies on the signs in the anticommutation relations. In the full Pauli family, for instance, about half the keys commute with any given key. Even one other commuting key is enough to spoil the cancellation used by the direct attack. This raises the question of which Pauli Encodings resist all attacks. Ragavan's spectral bound \cite{Rag26} answers it when the commutation signs of the keys are balanced. We apply it to the three efficient candidates proposed in \cite[Sec.~1.1.3]{BDF26}, for which strong security was conjectured there. These candidates use only eigenstates of \(X\) and \(Z\), like the BB84 family \(\{X,Z\}^{\otimes n}\), which can be broken with probability \(\cos^2(\pi/8)\) \cite[Prop.~5.1]{BDF26}. They differ from it by identity factors, which turn out to give strong security:

\begin{result}[Strong Security of Three Pauli Encodings, Informal Version of \Cref{thm:security}]
\label{res:security}
The three efficient candidates proposed in \cite[Sec.~1.1.3]{BDF26}, namely the real Pauli family, the HZH family with a uniform nonzero mask, and the HZH family with a uniform half-weight mask, are strongly unclonable-indistinguishable secure.
\end{result}

The proof applies Ragavan's bound, which controls the winning probability by the norm of the commutation-sign matrix of the keys. A pairing argument gives the exact value of the fixed-weight HZH game up to half weight, and the leading asymptotic advantage for the uniform nonzero mask. For the anticommuting family, the same bound tends to the trivial upper bound, in agreement with \Cref{res:attack}.

\subsection{Related Work}
\label{sec:related}

Unclonable cryptography builds on the no-cloning theorem \cite{WZ82,Die82} and on Wiesner's conjugate coding \cite{Wie83}. Gottesman introduced unclonable encryption \cite{Got03}, and Broadbent and Lord introduced the cloning game studied here \cite{BL20}. Ananth and Kaleoglu constructed reusable unclonable encryption schemes and related unclonable-indistinguishable security to copy-protection \cite{AK21}. Ananth, Kaleoglu, Li, Liu, and Zhandry achieved unclonable indistinguishability in the quantum random oracle model, and showed that a large class of schemes cannot achieve it \cite{AKLLZ22}. Majenz, Schaffner, and Tahmasbi gave a general cloning attack and structural limitations for information-theoretic schemes \cite{MST21}.

Security proofs in this area often go through monogamy-of-entanglement games, introduced by Tomamichel, Fehr, Kaniewski, and Wehner \cite{TFKW13}. In their game, the referee measures each qubit in a uniformly random BB84 basis, and the optimal winning probability is \(\cos^2(\pi/8)\) per qubit. Broadbent and Culf proved that optimal strategies for this game are rigid \cite{BC23}, and coset states lead to related games used in unclonable cryptography \cite{CLLZ21,CV22}.

Our upper bounds are sum-of-squares certificates in a noncommutative polynomial algebra. They are dual to the semidefinite hierarchy of Navascu\'es, Pironio, and Ac\'in \cite{NPA07,NPA08} and its extension to noncommutative polynomial optimization \cite{PNA10}, which underlie the numerical evidence of \cite{BBCNPR26,BDF26}. The winning probability of the constant attack is also verified in Lean~4 \cite{dMU21} with Mathlib \cite{Mat20}, starting from its expanded Born score.

\subsection{Open Questions}
\label{sec:open}

\begin{openquestion}
\label{oq:limit}
What is the exact value of \(p_\infty\)?
\end{openquestion}

\noindent We have \(17/32\leq p_\infty<0.543794\). In particular, can one improve the auxiliary correlations in \cref{eq:aux-expectations} with a common state and one independent copy of a fixed state per key? Any such improvement in their sum would give a better lower bound for all \(K\).

\begin{openquestion}
\label{oq:first}
What is the smallest number of keys \(K^*\) for which Conjecture~1 of \cite{BBCNPR26} fails?
\end{openquestion}

\noindent We have \(77\leq K^*\leq205\). It is also open whether the conjecture fails for every \(K\geq K^*\). The sequence \((p_K)\) is nonincreasing, but so is the conjectured value \(1/2+1/(2\sqrt K)\).

\subsection{Code and Certificates}
\label{sec:code}

The verification scripts, exact certificates and Lean files are available in our GitHub repository:
\begin{center}
\url{https://github.com/Pierre-Botteron/Insecure-Anticommuting-Unclonable-Bit}
\end{center}
We describe what is checked in \Cref{app:local-calculation,app:certs,app:collective}. The certificates and the strategy data suffice to verify the computer-assisted results without repeating the numerical searches.

\subsection{Acknowledgments}

The author thanks Ion Nechita for insightful discussions and for suggesting the connection with lifting. This work involved many exchanges with OpenAI's GPT~6.3 Astra and Anthropic's Claude Opus~5.5, which the author used to develop the attacks, to explore and check the proofs and certificates, and to draft the manuscript. The author has gone through the content personally, both to understand it and to make the exposition clearer, and takes full responsibility for the content of this paper. The author was supported by the ANR project PraQPV, with reference number \href{https://doi.org/10.67599/ANR-24-CE47-3023}{ANR-24-CE47-3023}.

\section{Preliminaries}
\label{sec:preliminaries}

All Hilbert spaces are finite-dimensional, with no bound on the adversaries' output dimensions. A \emph{reflection} is a Hermitian unitary. We write \([K]=\{1,\ldots,K\}\), \(\Id\) for an identity operator, and \(\opnorm{\cdot}\) for the operator norm. Tensor factors on which an operator acts as the identity are usually omitted. We write \(X,Y,Z\) for the Pauli matrices, so \(X\) flips a computational-basis bit, \(Z\ket b=(-1)^b\ket b\), and \(Y=\ie XZ\).

\Needspace{9\baselineskip}
\begin{definition}[Pauli Encoding and Cloning Game]
\label[definitioncore]{def:pauli}
Let \(\cK\) be a list of \(K\) keys with associated nonidentity \(n\)-qubit Pauli strings \(G_i\in\pauli_n:=\{\Id_2,X,Y,Z\}^{\otimes n}\). The same string may appear under several labels. For uniform independent \(x\in\bits\) and \(i\in[K]\), Alice sends the ciphertext:
\[
   \rho_{x|i}\,=\,\frac{\Id+(-1)^xG_i}{d}\,,\qquad d\,=\,2^n\,.
\]
The Pirate applies a quantum channel to the ciphertext and distributes its two outputs to Bob and Charlie. Once they learn \(i\), they each make a local binary measurement and win if both outputs equal \(x\). The optimal winning probability is:
\begin{equation}
\label{eq:pstar}
  p^*(\cK)\,=\,\Prob^*(\mathrm{win\ cloning}\mid\cK)
  \,:=\,\sup\ \Prob\bigl(\text{\normalfont Bob and Charlie both output }x\bigr)\,,
\end{equation}
where the supremum is over all Pirate channels and all local binary measurements of Bob and Charlie.
\end{definition}

We also use this definition for any family of traceless reflections on \(\mathbb C^d\). Measuring \(G_i\) recovers \(s=(-1)^x\) with certainty, so the encoding is correct. Following \cite{BDF26}, take the security parameter to be \(\lambda=\lceil\log_2 K\rceil\). For a family of encodings, weak unclonable-indistinguishable security means \(p^*(\cK)\leq 1/2+o(1)\) as \(\lambda\to\infty\). Strong security requires \(p^*(\cK)-1/2\) to be negligible in \(\lambda\), meaning it eventually decays faster than any inverse polynomial in \(\lambda\). Correctness, efficient key sampling, encryption and decryption, and unclonable-indistinguishable security are the requirements for an unclonable bit.

For fixed \(i\), denote the local reflections of Bob and Charlie by \(B_i,C_i\). Binary POVMs can be implemented by reflections on enlarged local spaces with fixed ancillas. For instance, a self-adjoint contraction \(B\) can be realized as the first-block compression of the reflection with diagonal blocks \(B,-B\) and off-diagonal blocks \((\Id-B^2)^{1/2}\). For an isometric split \(V\), the conditional success probability on a ciphertext \(\rho\) of sign \(s\) is:
\begin{equation}
\label{eq:winning-projector}
  \frac14\Tr\Bigl[\rho\, V^\dagger(\Id+sB_i)(\Id+sC_i)V\Bigr]\,.
\end{equation}

\subsection{Monogamy-of-Entanglement Formulation}
\label{sec:moe}

In a monogamy-of-entanglement (MoE) game the players supply a tripartite state \(\sigma_{\A\B\C}\). On key \(i\), the referee measures \(A_i\) on \(\A\), while Bob and Charlie measure \(B_i,C_i\). They win if all three signs agree. For this strategy the winning probability is:
\begin{equation}
\label{eq:moe-winning}
  p_{\mathrm{MoE}}(\sigma,B,C)\,=\,
  \frac14+\frac{1}{4K}\sum_{i=1}^{K}\Tr\Bigl[\sigma(A_iB_i+A_iC_i+B_iC_i)\Bigr]\,.
\end{equation}
This follows by summing the projectors onto three equal signs. We write \(p^*_{\mathrm{MoE}}(A_1,\ldots,A_K)\) for the optimum over states and measurements.

For the cloning game set \(A_i=G_i^{\mathsf T}\), where the transpose is in the basis used to define \(\ket\Omega=d^{-1/2}\sum_{a=1}^d\ket a\ket a\). If the Pirate's channel is \(\Phi\), use the normalized Choi state \((\mathrm{id}\otimes\Phi)(\ket\Omega\!\bra\Omega)\). Measuring the referee's projector \((\Id+sA_i)/2\) on the first half gives sign \(s\) with probability \(1/2\) and prepares \((\Id+sG_i)/d\) at the input of \(\Phi\). This is the identity \((M\otimes\Id)\ket\Omega=(\Id\otimes M^{\mathsf T})\ket\Omega\) applied to the projector. Thus the cloning value is bounded by the MoE value, \(p^*(G_1,\ldots,G_K)\leq p^*_{\mathrm{MoE}}(G_1^{\mathsf T},\ldots,G_K^{\mathsf T})\). For Pauli strings the transpose can also be absorbed by a known, key-dependent sign change on all three outcomes. For anticommuting families we prove equality in \Cref{prop:monotonic}.

\subsection{The Anticommuting Family}
\label{sec:anticommuting}

An anticommuting encoding uses \(G_iG_j=-G_jG_i\) for all \(i\ne j\). This is the candidate introduced in \cite{BBCNPR26}. For \(K\geq2\), each \(G_i\) is traceless, since conjugation by any \(G_j\) with \(j\ne i\) sends \(G_i\) to its negative. On \(n\) qubits one can take the \(2n+1\) generators \(Z^{\otimes(j-1)}\otimes X\otimes\Id_2^{\otimes(n-j)}\), \(Z^{\otimes(j-1)}\otimes Y\otimes\Id_2^{\otimes(n-j)}\) for \(j\in[n]\), and \(Z^{\otimes n}\). Taking subsets realizes each \(K\geq2\).

Anticommutation implies \((\sum_i G_i)^2=K\Id\) and
\(\{K^{-1/2}\sum_jG_j,G_i\}=2\Id/\sqrt K\), where \(\{\cdot,\cdot\}\) is the anticommutator. Measuring \(K^{-1/2}\sum_jG_j\) on a state in the \(s\)-eigenspace of \(G_i\) therefore returns \(s\) with probability \(1/2+1/(2\sqrt K)\). The Pirate can copy that outcome for both players. Conjecture~1 of \cite{BBCNPR26} asserts that this simple strategy is optimal, in the form of the following operator inequality:

\Needspace{8\baselineskip}
\begin{conjecture}[{\cite[Conj.~1]{BBCNPR26}}]
\label{conj:bbcnpr}
Let \(\Gamma_1,\ldots,\Gamma_K\) be pairwise anticommuting reflections on \(\mathbb C^d\). For all reflections \(U_1,\ldots,U_K\) on \(\mathbb C^D\):
\begin{equation}
\label{eq:conjecture}
 \opnorm{W_K(U)}\,\leq\,K+2\sqrt K\,,\qquad
 W_K(U)\,=\,\sum_{i=1}^K\Bigl[\Gamma_i\otimes\bigl(U_i\otimes\Id+\Id\otimes U_i\bigr)
                   +\Id\otimes U_i\otimes U_i\Bigr]\,.
\end{equation}
\end{conjecture}

For \(K\geq2\), the choice \(U_i=\Id\) shows that the bound would be tight, since \(\sum_i\Gamma_i\) is traceless and squares to \(K\Id\). Take the referee's observables \(A_i=\Gamma_i\) in \cref{eq:moe-winning}, and let Bob and Charlie use the same reflections \(B_i=C_i=U_i\). Then \(4Kp_{\mathrm{MoE}}-K\) is the expectation of \(W_K(U)\) in the state \(\sigma\). Different reflections reduce to this symmetric case: take \(U_i=B_i\oplus C_i\) and restrict \(W_K(U)\) to the invariant subspace on which the second factor is Bob's space and the third factor is Charlie's space. Hence \Cref{conj:bbcnpr} for a given \(K\) implies \(p^*(\cK)\leq p^*_{\mathrm{MoE}}\leq 1/2+1/(2\sqrt K)\) for every anticommuting family of size \(K\). By \Cref{prop:monotonic} below, these optimal values depend only on \(K\), and we denote their common value by \(p_K\).

\Needspace{10\baselineskip}
\section{The Anticommuting Attack}
\label{sec:attack}

We now prove our main result. \Cref{sec:how-attack} and \Cref{fig:attack} describe what the Pirate, Bob, and Charlie do. The proof separates the dependence on \(K\) from a calculation on six registers. The former uses only commutation signs. The latter is where the advantage over a shared random guess comes from.

\begin{theorem}[A Constant Winning Probability]
\label{thm:attack}
Let \(G_1,\ldots,G_K\) be pairwise anticommuting reflections on \(\cH\). There exist an isometry \(V\colon\cH\to\cH_{\B}\otimes\cH_{\C}\), reflections \(B_i\) on \(\cH_{\B}\), and reflections \(C_i\) on \(\cH_{\C}\) such that, for every \(i\in[K]\):
\begin{equation}
\label{eq:compression}
 V^\dagger B_i V\,=\,\tfrac{3}{16}G_i\,,\qquad
 V^\dagger C_i V\,=\,\tfrac{3}{16}G_i\,,\qquad
 V^\dagger B_i C_i V\,=\,\tfrac34\Id\,.
\end{equation}
When the Pirate applies \(V\), Bob and Charlie measure \(B_i,C_i\) and both recover the correct sign with probability \(17/32\) on any input supported on either eigenspace of \(G_i\).
\end{theorem}

\begin{proof}
The Pirate uses a common triple of registers \(\R,\D,\E\) of dimensions \(2,3,4\) and one triple \(\S_i,\F_i,\H_i\) of dimensions \(2,4,3\) per key. Let \(\ket{\xi}=\ket p_{\R\D\E}\bigotimes_{i=1}^K\ket q_{\S_i\F_i\H_i}\), where \(\ket p,\ket q\) and the reflections \(M,N\) on \(\mathbb C^3\otimes\mathbb C^4\) are specified in \Cref{app:local-calculation}. Set:
\begin{equation}
\label{eq:aux-ops}
 D_i\,=\,X_{\R}X_{\S_i}M_{\D\F_i}\,,\qquad P_i\,=\,Z_{\R}Z_{\S_i}\,,\qquad
 N_i\,=\,N_{\H_i\E}\,,\qquad L_i\,=\,P_iN_i\,.
\end{equation}
The \(P_i\)'s commute, and \(N_i\) has disjoint support from every \(P_j,D_j\). Commuting \(D_i\) through \(P_j\) gives one minus sign on \(\R\), and a second one on \(\S_i\) when \(i=j\). Hence:
\begin{equation}
\label{eq:local-cross-sign}
 D_iP_j\,=\,(-1)^{\ind{i\ne j}}P_jD_i\,.
\end{equation}
In particular \(D_i,L_i\) are commuting reflections for the same key. The calculation in \Cref{app:local-calculation} gives:
\begin{equation}
\label{eq:aux-expectations}
 \expect{D_i}_\xi\,=\,\expect{L_i}_\xi\,=\,\tfrac3{16}\,,
 \qquad \expect{D_iL_i}_\xi\,=\,\tfrac34\,.
\end{equation}

For \(z\in\bits^K\), let \(G^z=G_1^{z_1}\cdots G_K^{z_K}\) in increasing order and \(P^z=\prod_j P_j^{z_j}\). Write \(\A'\) for the ciphertext register, with Hilbert space \(\cH\), and append \(K\) qubits \(\T=(\T_1,\ldots,\T_K)\). The isometry that stores the product labels coherently is:
\begin{equation}
\label{eq:lift}
 J(\ket\phi\otimes\ket\eta)\,=\,2^{-K/2}\sum_{z\in\bits^K}
   G^z\ket\phi_{\A'}\otimes P^z\ket\eta\otimes\ket z_{\T}\,,\qquad
 V\ket\phi\,=\,J(\ket\phi\otimes\ket\xi)\,.
\end{equation}
Orthogonality of the \(\ket z\)'s and unitarity of \(G^z\otimes P^z\) give \(J^\dagger J=\Id\) and \(V^\dagger V=\Id\). The allocation of registers makes the following measurements local:
\[
\begin{array}{c@{\quad}l@{\qquad}l}
\toprule
 \text{Party} & \text{Registers} & \text{Observable on key }i\\
\midrule
 \text{Bob} & \A',\R,\D,(\S_j,\F_j)_{j\in[K]} & B_i\,=\,G_i^{\A'}D_i\\[2pt]
 \text{Charlie} & \T,\E,(\H_j)_{j\in[K]} &
      C_i\,=\,X_{\T_i}\bigl(\prod_{j>i} Z_{\T_j}\bigr)N_i\\
\bottomrule
\end{array}
\]

Bob's \(G_i\) crosses \(G^z\) with the sign \((-1)^{\sum_{j\ne i}z_j}\). By \cref{eq:local-cross-sign}, \(D_i\) crosses \(P^z\) with the same sign. The product is \(+1\), so \(B_iJ=J(G_i\otimes D_i)\). To compute Charlie's action, flip the \(i\)-th bit and write \(w=z\oplus e_i\) for the resulting label. Moving \(G_i\) across the suffix of the ordered word gives:
\[
 (-1)^{\sum_{j>i}z_j}G^z\,=\,G^wG_i\,,\qquad N_iP^z\,=\,P^wL_i\,.
\]
Thus \(C_iJ=J(G_i\otimes L_i)\), where the phase in the first identity is exactly the one corrected by \(\prod_{j>i}Z_{\T_j}\). The two identities give \(B_iC_iJ=J(\Id\otimes D_iL_i)\). Compressing to \(\ket{\xi}\) on the auxiliary registers gives \cref{eq:compression}. For an input state of sign \(s\), \cref{eq:winning-projector} now equals \(\frac14(1+\frac3{16}+\frac3{16}+\frac34)=17/32\).
\end{proof}

We will use the same isometry \(J\) with other auxiliary states. In fact, if \(P_j\) are commuting reflections on Bob's auxiliary registers, \(D_i\) is a reflection on his registers satisfying \cref{eq:local-cross-sign}, and \(N_i\) is a reflection on Charlie's, the same proof gives, for either plaintext and any unit auxiliary vector \(\ket\xi\):
\begin{equation}\label{eq:general-score}
 p_i\,=\,\frac14\bra{\xi}(\Id+D_i)(\Id+P_iN_i)\ket{\xi}\,.
\end{equation}
In particular, the calculation does not require independence between the auxiliary registers.

The channel has finite-dimensional outputs with \(O(K)\) additional qubits. It is the circuit of \Cref{fig:attack}: the label qubits start in \(\ket+\), and \(J\) applies the controlled operations \(G_j\otimes P_j\) for \(j=K,\ldots,1\), so that the last one applied is the leftmost factor of \(G^z\). For a Pauli implementation, these are controlled Pauli operations. The constant advantage \(1/32\) is independent of \(K\), so the anticommuting candidate fails weak unclonable-indistinguishable security. The same construction also refutes \Cref{conj:bbcnpr} for large \(K\):

\begin{corollary}[Counterexamples to \Cref{conj:bbcnpr}]
\label[corollarycore]{cor:conjecture}
Let \(K\geq257\), and let \(\Gamma_1,\ldots,\Gamma_K\) be pairwise anticommuting reflections on \(\mathbb C^d\). There exist reflections \(U_1,\ldots,U_K\) on a common finite-dimensional space such that the operator \(W_K(U)\) in \cref{eq:conjecture} satisfies:
\begin{equation}
\label{eq:conjecture-witness}
 \opnorm{W_K(U)}\,\geq\,\frac{9K}{8}\,>\,K+2\sqrt K\,.
\end{equation}
\end{corollary}

\begin{proof}
Apply \Cref{thm:attack} to \(G_i=\Gamma_i^{\mathsf T}\), and take \(U_i=B_i\oplus C_i\) on \(\cH_{\B}\oplus\cH_{\C}\). The operator \(W_K(U)\) acts on \(\mathbb C^d\otimes(\cH_{\B}\oplus\cH_{\C})\otimes(\cH_{\B}\oplus\cH_{\C})\) and leaves invariant the subspace \(\mathbb C^d\otimes\cH_{\B}\otimes\cH_{\C}\), on which its summands are \(\Gamma_iB_i+\Gamma_iC_i+B_iC_i\). By \cref{eq:compression} and the identity \(\bra\Omega A\otimes R\ket\Omega=\Tr(A^{\mathsf T}R)/d\), the unit vector \((\Id\otimes V)\ket\Omega\) gives expectation \(3/16+3/16+3/4=9/8\) in each summand. Finally \(9K/8>K+2\sqrt K\) exactly when \(K>256\).
\end{proof}

\section{When Does the Conjecture Fail?}
\label{sec:validity}

The attack of \Cref{thm:attack} beats the normalized-sum strategy as soon as \(K>256\). Is \(257\) the first counterexample? To answer this question, let:
\[
 K^*\,=\,\min\{K\geq2:p_K>1/2+1/(2\sqrt K)\}\,.
\]
We prove that \(77\leq K^*\leq205\). We first rule out all attacks for \(K\leq76\) that would beat the conjectured value. We then give a second attack for \(205\leq K\leq256\).

\subsection{An Exact Upper Bound for Few Keys}

In the MoE formulation of an anticommuting family, set \(b_i=A_iB_i\) and \(c_i=A_iC_i\). These are reflections with:
\begin{equation}
\label{eq:signed-word-relations}
  b_ic_j\,=\,(-1)^{\ind{i\ne j}}c_jb_i\,,
\end{equation}
since \(A_i\) anticommutes with \(A_j\) for \(i\ne j\) and commutes with \(B_j,C_j\). Put \(W=\sum_i(b_i+c_i+b_ic_i)\). By \cref{eq:moe-winning}, its expectation is \(4Kp_{\mathrm{MoE}}-K\). Moreover \(W\succeq-K\Id\), since each \((\Id+b_i)(\Id+c_i)\) is positive semidefinite. For the operator of \Cref{conj:bbcnpr}, the reflections \(b_i=\Gamma_i\otimes U_i\otimes\Id\) and \(c_i=\Gamma_i\otimes\Id\otimes U_i\) satisfy \cref{eq:signed-word-relations} and give \(W=W_K(U)\). Therefore both the conjecture and the bound on \(p^*_{\mathrm{MoE}}\) follow from the positivity, in every representation of \cref{eq:signed-word-relations} by reflections, of the operator:
\begin{equation}
\label{eq:HK}
  H_K\,=\,(K+2\sqrt K)\Id-W\,.
\end{equation}
We use only these cross relations and the reflection identities. No relation is assumed between different \(b_i\)'s, nor between different \(c_i\)'s.

\Needspace{8\baselineskip}
\begin{theorem}[The Conjecture Holds up to \(K=76\)]
\label{thm:validity}
For \(1\leq K\leq 76\), the operator \(H_K\) in \cref{eq:HK} is positive semidefinite in every representation of \cref{eq:signed-word-relations} by reflections. Consequently, \Cref{conj:bbcnpr} holds for these values of \(K\). Moreover, for \(2\leq K\leq76\), every family of \(K\) pairwise anticommuting reflections has optimal cloning and MoE winning probabilities:
\begin{equation}
\label{eq:finite-values}
  p_K\,=\,\frac12+\frac1{2\sqrt K}\,.
\end{equation}
\end{theorem}

\begin{proof}
For \(1\leq K\leq7\), the positivity of \(H_K\) has a short sum-of-squares proof. This range was first established in \cite{BBCNPR26}, and we include a proof for completeness. Let \(s=\sqrt K\), \(x=\frac12\sum_i(b_i+c_i)\), \(y_i=(b_i-c_i)/2\), \(y=\sum_i y_i\), and \(P=\sum_i y_i^2\). The cross relations give \(x^2-y^2=\sum_i b_ic_i=K\Id-2P\), and hence:
\[
 H_K\,=\,\frac{(x-s\Id)^2}{s}+\frac1s\sum_{i<j}(y_i-y_j)^2
        +\left(2-\frac{K-2}{s}\right)P\,.
\]
The last coefficient is positive exactly when \(K-2\sqrt K-2<0\), that is, for \(K\leq7\).

For the remaining values of \(K\), it is convenient to prove a slightly stronger inequality at selected numbers \(N\) of keys. Put \(S_N=\sum_i(b_i+c_i)\) and \(Q_N=\sum_i b_ic_i\), and define:
\begin{equation}\label{eq:beta}
 H_{N,\beta}\,=\,2\sqrt N\Id-S_N+\beta(N\Id-Q_N)\,.
\end{equation}
We have \(H_N=H_{N,1}\) and \(N\Id-Q_N=\frac12\sum_i(b_i-c_i)^2\succeq0\). Thus a certificate with \(0\leq\beta\leq1\) proves \(H_N\succeq0\). In fact, it proves \(H_K\succeq0\) whenever \(\beta^2 N\leq K\leq N\).

To see this, suppose \(r=N-K>0\). Append a qubit and a register carrying \(r\) anticommuting reflections \(g_1,\ldots,g_r\) whose sum has largest eigenvalue \(\sqrt r\). For \(r=1\) take \(g_1=Z\). Extend any representation on \(K\) labels to \(N\) labels by setting:
\[
 b'_i\,=\,b_i\otimes Z\otimes\Id\,,\quad c'_i\,=\,c_i\otimes Z\otimes\Id
 \quad(i\leq K)\,,\qquad b'_{K+j}\,=\,c'_{K+j}\,=\,\Id\otimes X\otimes g_j\,.
\]
These reflections satisfy \cref{eq:signed-word-relations}. Take the expectation on the added registers in a product state with \(\expect Z=\sqrt{K/N}\), \(\expect X=\sqrt{r/N}\) and \(\expect{\sum_jg_j}=\sqrt r\). This gives:
\[
 0\,\preceq\,2\sqrt N\Id-\sqrt{K/N}\,S_K-\frac{2r}{\sqrt N}\Id
       +\beta(K\Id-Q_K)
 \,=\,\sqrt{K/N}\,H_{K,\beta\sqrt{N/K}}\,.
\]
Since \(\beta\sqrt{N/K}\leq1\), this proves the claim. In particular, we do not need to assume that validity of the conjecture is monotone in \(K\).

\Cref{sec:finite-cert} gives exact certificates for \cref{eq:beta} covering \(8\leq K\leq76\). For instance, the single certificate at \(N=51\) has \(\beta=0.9302396194\) and covers \(45\leq K\leq51\).

Since \(W\succeq-K\Id\), positivity of \(H_K\) gives \(\opnorm{W}\leq K+2\sqrt K\) in every representation, which includes \Cref{conj:bbcnpr}. It also gives \(p_{\mathrm{MoE}}\leq1/2+1/(2\sqrt K)\) for arbitrary separate reflections \(B_i,C_i\) of Bob and Charlie, and thus the same bound for the cloning game by \Cref{sec:moe}. Conversely, the normalized-sum strategy of \Cref{sec:anticommuting} reaches \(1/2+1/(2\sqrt K)\) in the cloning game, and the cloning value of \(\Gamma_1^{\mathsf T},\ldots,\Gamma_K^{\mathsf T}\) is a lower bound on the MoE value of \(\Gamma_1,\ldots,\Gamma_K\).
\end{proof}

The degrees needed in this proof increase rather abruptly. In \Cref{sec:degrees} we show that the minimum degree before squaring, using only the signed relations, is as follows:
\[
\begin{array}{c|ccccc}
 K&1\text{--}7&8\text{--}16&17\text{--}40&41\text{--}70&71\text{--}76\\
 \hline
 \text{Minimum degree}&1&2&3&4&5
\end{array}
\]
In particular, the numerical results at level three up to \(K=40\) in \cite[Sec.~5.4]{BDF26} stop exactly where degree three ceases to suffice in this algebra.

\subsection{A Second Attack for Finitely Many Keys}
\label{sec:finiteattack}

In \Cref{thm:attack}, the common registers are independent of all the key registers. Moreover, once \(i\) is revealed, the auxiliary measurements only use the common registers and the \(i\)-th triple. At finite \(K\), we can relax both restrictions. We add a small amplitude in which one key register is correlated with the common register, summing coherently over its \(K\) possible locations. Each player then uses the other \(K-1\) registers on his side to adjust his measurement.

\begin{theorem}[Counterexamples from \(205\) Keys Onwards]
\label{thm:finiteattack}
For every \(K\geq205\), we have \(p_K>1/2+1/(2\sqrt K)\). In particular, \Cref{conj:bbcnpr} fails for every such \(K\).
\end{theorem}

\begin{proof}
For \(205\leq K\leq256\), the strategy in \Cref{app:collective} gives, for every key and either sign, a winning probability \(p\) satisfying:
\[
 K(4p-2)-2\sqrt K\,>\,0.009\,.
\]
For \(K\geq257\), apply \Cref{thm:attack}. In both cases the corresponding MoE strategy contradicts the conjectured bound by the direct-sum argument of \Cref{sec:anticommuting}.
\end{proof}

This proves \Cref{res:validity}. We emphasize that the second attack is only needed to lower the upper bound on \(K^*\). The proof of insecurity for arbitrarily large \(K\) remains the constant-size calculation and the lifting argument of \Cref{sec:attack}.

\section{The Limiting Value}
\label{sec:limit}

The anticommuting problem depends only on the number \(K\) of keys. To show this, we turn an arbitrary MoE strategy into a cloning strategy for any choice of anticommuting encryption observables.

\begin{proposition}[Equivalence and Monotonicity]
\label[propositioncore]{prop:monotonic}
For \(K\geq2\), the optimal cloning and MoE probabilities for anticommuting families of size \(K\) all have a common value \(p_K\). The sequence \((p_K)_{K\geq2}\) is nonincreasing.
\end{proposition}

\begin{proof}
\Cref{sec:moe} gives the reduction from the cloning game to an MoE game. Conversely, fix an MoE strategy with referee observables \(A_1,\ldots,A_K\) that pairwise anticommute. We may purify its state into one player's space, so write it as \(\ket\psi_{\A\B\C}\). On the ciphertext register \(\A'\) and the referee's register \(\A\), define \(\Lambda_i=G_i\otimes A_i\). All \(\Lambda_i\)'s commute because exchanging \(i\) and \(j\) incurs two minus signs. On \(\A'\A\B\C\) define the isometry:
\[
 J_{\mathrm{c}}\ket\eta\,=\,
    2^{-K/2}\sum_{z\in\bits^K}\Bigl(\prod_j \Lambda_j^{z_j}\Bigr)\ket\eta\otimes\ket z_{\T}\,.
\]
The Pirate applies \(J_{\mathrm c}\) to the ciphertext with \(\ket\psi\) appended, then sends \(\A'\A\B\) to Bob and \(\T\C\) to Charlie. Bob measures \(\Lambda_i B_i\), and Charlie measures \(X_{\T_i}C_i\). Commutation of the \(\Lambda_i\)'s and a reindexing at coordinate \(i\) give \(\Lambda_iJ_{\mathrm c}=J_{\mathrm c}\Lambda_i=X_{\T_i}J_{\mathrm c}\). Therefore, for a ciphertext of sign \(s\), the probability both recover \(s\) is:
\[
 \frac14\bra\psi(\Id+A_iB_i)(\Id+A_iC_i)\ket\psi\,,
\]
which is exactly the conditional MoE winning probability on key \(i\). This direction works for any prescribed families \(G_i\) and \(A_i\). Together the two reductions give the common value.

Given a strategy with \(K+1\) anticommuting keys, discard a key with lowest conditional winning probability. The resulting strategy on \(K\) keys has an average score at least as large. Taking suprema shows \(p_K\geq p_{K+1}\).
\end{proof}

\begin{theorem}[The Asymptotic Interval]
\label{thm:limits}
The limit \(p_\infty:=\lim_{K\to\infty}p_K\) exists and satisfies:
\begin{equation}
\label{eq:limit-interval}
  \frac{17}{32}\,\leq\,p_\infty
  \,\leq\,U\,:=\,\frac{21751754932216503276528089983}{40000000000000000000000000000}
  \,<\,0.5437938734\,.
\end{equation}
More precisely, \(p_K\leq U+121/(K-8)\) for every \(K>8\).
\end{theorem}

\begin{proof}
Monotonicity and \Cref{thm:attack} give existence and the lower bound. The upper bound follows from the limiting certificate in \Cref{sec:limit-cert}. Its positive semidefinite forms yield \(p_K\leq U+121/(K-8)\) for \(K>8\). Thus \(p_\infty\leq U\).
\end{proof}

The two lower bounds play different roles. The improvement in \Cref{thm:finiteattack} concerns finitely many values of \(K\). The constant attack of \Cref{thm:attack} gives the lower endpoint of \cref{eq:limit-interval} for arbitrarily large \(K\).

\section{Winning Probabilities on Other Encodings}
\label{sec:comparison}

\subsection{The Same Construction on a Pauli List}

Consider a Pauli Encoding whose key strings \(Q_1,\ldots,Q_K\) are listed in a fixed order, with repeated strings allowed. The Pirate may substitute \(Q_i\) for \(G_i\) throughout \Cref{sec:attack}. For a key \(i\), let:
\[
 L_i^-\,=\,\{j<i:Q_iQ_j=Q_jQ_i\}\,,\qquad L_i^+\,=\,\{j>i:Q_iQ_j=Q_jQ_i\}\,,
 \qquad h_i^\pm\,=\,\ind{L_i^\pm=\varnothing}\,,
\]
and let \(c_i=1+|L_i^-|+|L_i^+|\) be the number of labels whose strings commute with \(Q_i\), including its own label.

\begin{proposition}[The Attack on a Pauli Encoding]
\label[propositioncore]{prop:pauli-attack}
With the strings \(Q_i\) in place of the \(G_i\)'s, the construction of \Cref{thm:attack} wins on key \(i\), for either plaintext, with probability:
\begin{equation}
\label{eq:fixed-order}
 p_i^{\mathrm{dir}}\,=\,\frac14\Bigl(1+\tfrac3{16}h_i^-h_i^+
                                  +\tfrac3{16}h_i^++\tfrac34 h_i^-\Bigr)\,.
\end{equation}
If the Pirate chooses an independent uniform ordering of the labels and shares it with both players, the winning probability on key \(i\), averaged over the ordering, is:
\begin{equation}
\label{eq:random-order}
 \overline p_i^{\mathrm{dir}}\,=\,\frac14+\frac{15}{64c_i}
                                      +\frac{3}{64}\ind{c_i=1}\,.
\end{equation}
In every ordering, a key with \(c_i>1\) has winning probability at most \(7/16\).
\end{proposition}

\begin{proof}
On a branch \(z\) define \(u_\pm(z)=(-1)^{\sum_{j\in L_i^\pm}z_j}\). Each commuting key carries a minus sign relative to the cancellation in the proof of \Cref{thm:attack}. Bob's \(Q_i\) crosses \(Q^z=Q_1^{z_1}\cdots Q_K^{z_K}\) with a sign only for the anticommuting factors, while \(D_i\) crosses \(P^z\) with a sign for every \(j\ne i\). In the intertwining identity for Bob this leaves \(u_-(z)u_+(z)\). Charlie corrects the sign of every factor \(j>i\), while moving \(Q_i\) across the suffix gives a sign only for the anticommuting ones. In the identity for Charlie this leaves \(u_+(z)\). Both signs are unchanged by flipping \(z_i\), so the identity for the product \(B_iC_i\) carries \(u_-(z)\). Compression over the uniform label register replaces these signs by \(h_i^-h_i^+\), \(h_i^+\), and \(h_i^-\), respectively. The three coefficients in \cref{eq:aux-expectations} then give \cref{eq:fixed-order}. In a uniform ordering, the probabilities that \(i\) comes first and last among its \(c_i\) commuting labels are both \(1/c_i\), and both events hold only if \(c_i=1\). This gives \cref{eq:random-order}. If \(c_i>1\), then \(h_i^-=0\) or \(h_i^+=0\), so \cref{eq:fixed-order} is at most \(\frac14(1+\frac34)=\frac7{16}\).
\end{proof}

The winning probability of direct substitution is the average of \cref{eq:random-order} over the keys. By \Cref{prop:pauli-attack}, it beats a random guess only on keys that anticommute with all other keys, which win with probability \(17/32\). Since the key list is public, the players can use a shared fair coin, sent by the Pirate, on the other keys. The resulting winning probability is:
\[
 \frac12+\frac1{32}\cdot\frac{\abs{\{i\in[K]:c_i=1\}}}{K}\,.
\]
For an anticommuting family, \(c_i=1\) for every key, and this recovers \(17/32\).

The full nonidentity family \(\allkeys=\pauli_n\setminus\{\Id\}\) of \cite{Rag26,ARS26} has \(c_i=4^n/2-1\). Every nonzero Pauli label commutes with exactly half of all Pauli labels, and the identity is excluded. In the first-site restricted family \(\restkeys=\{X,Y\}\otimes\pauli_{n-1}\) of \cite{AS26}, \(c_i=4^{n-1}\). If the suffix of \(Q_i\) is the identity, the commuting keys have the same first Pauli. Otherwise, each choice of first Pauli fixes one sign for the suffix and exactly half the suffixes have that sign. For \(n\geq2\), no key of these two families has \(c_i=1\), so direct substitution gives no advantage.

\subsection{Targeting an Anticommuting Subset}

A more effective use of the attack is to fix a pairwise anticommuting list of Pauli strings \(R_1,\ldots,R_m\) before the game. The Pirate splits with respect to this list and also sends a shared fair bit. If the revealed observable is in the list, possibly with a known sign, Bob and Charlie run their prescribed measurements and correct the sign. Otherwise they return their shared bit.

\begin{corollary}[Targeting an Anticommuting Subset]
\label[corollarycore]{cor:subset}
Let \(q\) be the probability that the key observable equals \(\pm R_j\) for some \(j\in[m]\). The strategy above wins with probability:
\begin{equation}
\label{eq:subset-score}
  p^{\mathrm{sub}}\,=\,\frac12+\frac{q}{32}\,.
\end{equation}
\end{corollary}

\begin{proof}
By \Cref{thm:attack}, the players win with probability \(17/32\) when the key observable is in the list, and with probability \(1/2\) otherwise.
\end{proof}

The result applies to mixed ciphertexts and to repeated key labels. In the full Pauli family one may use the \(2n+1\) generators in \Cref{sec:anticommuting}. In \(\restkeys\) one may use \(X\) tensored with \(2n-1\) generators on \(n-1\) qubits, together with \(Y\otimes\Id\). For \(n=1\) this gives \(X,Y\). \Cref{tab:attack-scores} gives the resulting scores.

\begin{table}[htbp]
\centering
\begin{tabular}{@{}lll@{}}
\toprule
\bf Key family & \bf Direct substitution, uniform order & \bf Anticommuting subset\\
\midrule\addlinespace
\(\allkeys\) \cite{Rag26,ARS26,BBC26}
    & \(\displaystyle \frac14+\frac{15}{64(4^n/2-1)}\)
    & \(\displaystyle \frac12+\frac{2n+1}{32(4^n-1)}\)\\\addlinespace
\(\restkeys\) \cite{AS26}
    & \(\displaystyle \frac14+\frac{15}{64\cdot4^{n-1}}\)
    & \(\displaystyle \frac12+\frac{2n}{32\cdot 2\cdot4^{n-1}}\)\\\addlinespace
\bottomrule
\end{tabular}
\caption{Exact scores of two applications of the attack for \(n\geq2\). The uniform Clifford key in \cite[Def.~1]{BBC26} reduces to the full Pauli row after correcting the sign. These scores refer to the displayed strategies. The direct-substitution scores are below \(1/2\), so replacing them by a shared fair coin gives exactly \(1/2\).}
\label{tab:attack-scores}
\end{table}

These lists have maximum size inside the respective families. Indeed, the binary commutation form of an anticommuting list has off-diagonal entries \(1\) and diagonal entries \(0\). Its rank over \(\mathbb F_2\) is \(m\) for even \(m\) and \(m-1\) for odd \(m\), and cannot exceed \(2n\). If \(m=2n+1\), the Pauli labels span \(\mathbb F_2^{2n}\), and their sum is zero because it pairs to zero with every label. In \(\restkeys\) the first-site labels of \(X\) and \(Y\) are linearly independent. Their two multiplicities would both have to be even, contradicting \(m=2n+1\).

The Clifford group acts transitively on the nonidentity Pauli strings up to sign. In the Clifford scheme of \cite[Def.~1]{BBC26}, a uniform Clifford \(U\) therefore selects a uniform nonidentity string via \(UZ_1U^\dagger\), with a sign known from the key. One can correct for this sign and use the strategies in \Cref{tab:attack-scores}.

\subsection{Keys from a Unitary Ensemble}

The subset strategy has a variant for balanced reflections \(Q\) beyond Pauli strings. Put \(\tau=\Tr/d\), and fix \(R_1,\ldots,R_m\) as before. After \(Q\) is revealed, Bob and Charlie choose the index with the largest \(\abs{\tau(QR_i)}\) and relabel their outputs by the sign of \(\tau(QR_i)\). By \cref{eq:compression}, the circuit indexed by \(i\) gives success \(7/16+(3/32)\abs{\tau(QR_i)}\) for either sign of \(Q\). Taking the better of this response and a shared fair coin yields the exact score:
\begin{equation}
\label{eq:overlap-score}
 p^{\mathrm{overlap}}\,=\,\frac12+\frac3{32}\,
     \mathbb E_Q\Biggl[\biggl(\max_i\abs{\tau(QR_i)}-\frac23\biggr)_+\Biggr]\,,
 \qquad t_+\,=\,\max(t,0)\,.
\end{equation}
This recovers \cref{eq:subset-score} for Pauli labels when the \(R_i\)'s are Pauli strings.

For \(Q=UZ_1U^\dagger\) with \(U\) Haar-random, as in \cite{BC26,BBC26}, the second moment of \(\tau(QR_i)\) is \(1/(d^2-1)\). One way to see this is that the Haar and uniform Clifford second moments coincide by the unitary \(2\)-design property of the Clifford group. For Clifford keys the Pauli coefficients have squared magnitude \(1\) on the matching label and \(0\) elsewhere if \(R_i\) is a Pauli. For a general traceless reflection \(R_i\) the same average follows by expanding it in the orthonormal Pauli basis and using \(\tau(R_i^2)=1\). Since \((t-2/3)_+\leq t^2/3\) for \(t\in[0,1]\), \cref{eq:overlap-score} has advantage at most \(m/[32(d^2-1)]\) on Haar keys and on keys drawn from an exact unitary \(2\)-design. For \(d=2^n\), at most \(2n+1\) reflections on \(\mathbb C^d\) pairwise anticommute, because they generate a representation of a Clifford algebra whose irreducible representations have dimension \(2^{\lfloor m/2\rfloor}\). The advantage is therefore at most \((2n+1)/[32(4^n-1)]\).

\subsection{Commuting Classes}
\label{sec:classes}

Suppose the key labels partition into classes that commute within each class and anticommute across different classes. Fix one representative \(R_c\) per class and set \(F_i=Q_i R_{c(i)}\). Each \(F_i\) commutes with every \(Q_j\), because the signs from its two factors cancel. Hence all \(F_i\)'s commute with each other. The Pirate can jointly measure the \(F_i\)'s, copy their outcomes \(f_i\) to both players, and split the post-measurement state using the attack on the representatives. An input of sign \(s\) for \(Q_i\) now has sign \(sf_i\) for \(R_{c(i)}\). Once \(i\) is revealed both players can multiply their answers by \(f_i\), giving \(17/32\) for every key when there are at least two classes. With one class the observables can be read jointly.

For example, the full-parity BB84 family \(\{X,Z\}^{\otimes n}\) has two classes, indexed by the parity of the number of \(X\)'s. The representative reduction just described allows a simpler final step. The Pirate measures \((R_0+R_1)/\sqrt2\) and copies the outcome. Its probability of returning the correct representative sign is \(\cos^2(\pi/8)\), so this recovers the optimal attack of \cite[Prop.~5.1]{BDF26}.

\section{Strong Security of Three Pauli Encodings}
\label{sec:security}

\Cref{sec:comparison} shows that our attack needs anticommuting keys, and that it gives little or no advantage on Pauli families in which most pairs of keys commute. We now bound the advantage of an arbitrary attack. We consider the three efficient candidates for strong unclonable-indistinguishable security proposed by Botteron, Designolle, and Fawzi \cite[Sec.~1.1.3]{BDF26}. They use only eigenstates of \(X\) and \(Z\), like the BB84 family \(\{X,Z\}^{\otimes n}\), which can be broken with probability \(\cos^2(\pi/8)\) (see \Cref{sec:classes} and \cite[Prop.~5.1]{BDF26}). The candidates differ from it by identity factors, and we show that these suffice for strong security.

The first candidate chooses a uniform nonidentity real Pauli string:
\[
 \realkeys\,=\,\{\Id_2,X,Z\}^{\otimes n}\setminus\{\Id_{2^n}\}\,.
\]
The other two use a uniform basis label \(\theta\in\bits^n\) and a mask \(a\in\bits^n\) sampled independently of \(\theta\). They take the observable \(H^\theta Z^a H^\theta\), where \(H\) is the Hadamard, \(H^\theta=\bigotimes_j H^{\theta_j}\), and \(Z^a=\bigotimes_j Z^{a_j}\). The mask is uniform among the nonzero masks for \(\hzall\) and among the weight-\(w\) masks for \(\hzw\). The third candidate is \(\hzw\) at \(w=\lceil n/2\rceil\).

On the support of \(a\), each local observable is independently \(X\) or \(Z\) with equal probability. Off the support it is the identity. Thus the relevant key can equivalently specify the support and the Pauli choice at each active site. For the upper bounds we may discard the redundant bits of \(\theta\). Given a reduced label, the two receivers can sample the missing bits by shared randomness and simulate the original revealed key with the same ciphertext and score.

\Needspace{12\baselineskip}
\begin{theorem}[The Three Candidates Are Strongly Secure]
\label{thm:security}
Write \(\beta(\cK)=2p^*(\cK)-1\). For arbitrary finite-dimensional adversaries:
\begin{align}
 \beta(\realkeys) &\,\leq\,\sqrt{\frac{2^n}{3^n-1}}\,, \label{eq:real-bound}\\
 2^{-w/2}\,\leq\,\beta(\hzw) &\,\leq\,2^{-\min(w,n-w)/2}
           &&(1\leq w\leq n)\,, \label{eq:fixed-weight-bound}\\
 \beta(\hzall) &\,\sim\,\left(\frac{1+1/\sqrt2}{2}\right)^n
           &&(n\to\infty)\,. \label{eq:all-asymptotic}
\end{align}
In particular, the value is exact in \cref{eq:fixed-weight-bound} when \(2w\leq n\). At \(w=\lceil n/2\rceil\) the upper bound is \(2^{-\lfloor n/2\rfloor/2}\). All three candidates are correct and efficient, with exponentially small advantage in their key length.
\end{theorem}

For \(w=n\), the family \(\hzw\) is the BB84 family \(\{X,Z\}^{\otimes n}\), and the upper bound in \cref{eq:fixed-weight-bound} is trivial, as it must be. The identity factors on half of the sites are what make the third candidate secure.

\subsection{A Bound from the Commutation Signs}

For a list of \(M\) equally likely keys \(Q_i\), write \(S_{ij}\in\{+1,-1\}\) for the sign in \(Q_iQ_j=S_{ij}Q_jQ_i\). Ragavan's bound \cite[Thm.~5.1]{Rag26} is:
\begin{equation}
\label{eq:spectral}
  \beta(\cK)\,\leq\,\sqrt{\frac{\opnorm{S}}{M}}\,.
\end{equation}
It also bounds the bias in the corresponding MoE game. \Cref{app:spectral-bound} gives the argument using the notation of \Cref{sec:preliminaries}. The bound is useful only when the commutation signs are balanced. For an anticommuting family, \(S=2\Id-\mathbf 1\mathbf 1^{\mathsf T}\), where \(\mathbf 1\) is the all-ones vector, so \(\opnorm S=K-2\) for \(K\geq4\) and \cref{eq:spectral} gives an upper bound on the bias tending to \(1\), in agreement with \Cref{thm:attack}. The same happens for the BB84 family \(\{X,Z\}^{\otimes n}\), whose two commuting classes give \(\opnorm S=M\).

In particular, any list of \(M\) distinct nonidentity Paulis has:
\begin{equation}
\label{eq:distinct-bound}
 \beta(\cK)\,\leq\,\sqrt{\frac{2^n}{M}}\,.
\end{equation}
To see this, label the \(4^n\) Pauli strings by binary pairs \(u=(x,z)\) in \(\mathbb F_2^{2n}\). For \(v=(x',z')\), the commutation sign is \((-1)^{x\cdot z'+z\cdot x'}\). The full sign matrix \(S_{\mathrm{full}}\) consequently satisfies \(S_{\mathrm{full}}S_{\mathrm{full}}^{\mathsf T}=4^n\Id\) by character orthogonality. A principal submatrix has norm at most \(\opnorm{S_{\mathrm{full}}}=2^n\). Taking \(M=3^n-1\) gives \cref{eq:real-bound}.

\subsection{Fixed-Weight HZH by Random Pairing}

For the lower bound in \cref{eq:fixed-weight-bound}, the Pirate measures each site in the eigenbasis of \(T=(X+Z)/\sqrt2\) and copies the outcomes to both players. After learning the support \(A=\operatorname{supp}(a)\), each player returns the product of those outcomes on \(A\). Write \(T_A\) for the product observable. For each key \(Q\), with \(\rho_s=(\Id+sQ)/2^n\), we have:
\[
 s\Tr(\rho_s T_A)\,=\,2^{-n}\Tr(QT_A)\,=\,2^{-|A|/2}\,.
\]
The first equality uses \(\Tr(T_A)=0\) for \(A\ne\varnothing\), and the second uses \(\Tr(XT)=\Tr(ZT)=\sqrt2\). The players' outputs always agree, so the bias is \(2^{-w/2}\).

For the upper bound, let \(r=\min(w,n-w)\). Draw a uniform random permutation of the \(n\) sites. Make \(r\) disjoint pairs, then select \(w-r\) sites as active singletons, leaving the other sites inactive. Activate one site in each pair by an independent fair choice. The resulting support has size \(w\) and its distribution is invariant under every permutation, so it is exactly uniform over the weight-\(w\) supports.

For an upper bound we can reveal the permutation to the Pirate before the split. Conditional on it, the two types of blocks have commutation matrices:
\[
 F\,=\,\begin{pmatrix}
 1&-1&1&1\\
 -1&1&1&1\\
 1&1&1&-1\\
 1&1&-1&1
 \end{pmatrix}
 \quad\text{for }X\Id_2,\ Z\Id_2,\ \Id_2X,\ \Id_2Z\,,
 \qquad
 G\,=\,\begin{pmatrix}1&-1\\-1&1\end{pmatrix}
 \quad\text{for }X,\ Z\,.
\]
Here juxtaposition in the pair labels denotes a tensor product. Since \(FF^{\mathsf T}=4\Id\) and \(\opnorm{G}=2\), the conditional sign matrix \(F^{\otimes r}\otimes G^{\otimes(w-r)}\) has norm \(2^w\) and size \(4^r2^{w-r}\). Equation~\eqref{eq:spectral} gives conditional bias at most \(2^{-r/2}\) for every permutation. This proves \cref{eq:fixed-weight-bound}.

\subsection{HZH with a Uniform Nonzero Mask}

The weight \(w\) has probability \(\binom nw/(2^n-1)\). The product measurement works for all weights at once, giving the lower bound \(L_n=((1+2^{-1/2})^n-1)/(2^n-1)\) on the bias. For the upper bound, reveal the weight to the Pirate. Apply \cref{eq:fixed-weight-bound} for \(w\leq n/2\), and use \cref{eq:distinct-bound} with \(M=2^w\binom nw\) for \(w>n/2\). It follows that:
\begin{align}
 L_n\,\leq\,\beta(\hzall)
 &\,\leq\,L_n+\frac{1}{2^n-1}\sum_{w>n/2}\sqrt{\binom nw}\,2^{(n-w)/2}\\
 &\,\leq\,L_n+\frac{2^{3n/4}}{(1-2^{-1/2})(2^n-1)}\,.
\end{align}
The last line uses \(\binom nw\leq 2^n\) and sums a geometric series. Because \(2^{3/4}<1+2^{-1/2}\), the error is \(o(L_n)\), which proves \cref{eq:all-asymptotic}.

\subsection{Correctness and Efficiency}

The three key spaces have \(\lambda=\Theta(n)\). For any of these keys, one can encrypt by choosing uniform local eigenvalue signs conditioned on their product being \((-1)^x\), preparing the corresponding eigenstates on the active sites, and preparing the maximally mixed state elsewhere. Decryption measures the active factors and takes their parity. The masks or Pauli labels can be sampled in expected polynomial time using uniform integer sampling and, for fixed weight, combinatorial unranking. A polynomial cutoff on the rejection sampler gives worst-case polynomial time with a negligible change in the key distribution. This establishes efficiency and the security claims of \Cref{thm:security}.

\subsection{Direct Substitution on These Candidates}

For comparison with \Cref{sec:comparison}, consider the direct substitution of these keys into the attack, with a uniformly random order. For \(n\geq2\), every key of the three families commutes with at least one other key label, where the HZH labels are the original pairs \((\theta,a)\). If the key acts as \(X\) or \(Z\) on every site, exchanging \(X\) and \(Z\) on two sites gives a commuting key. Otherwise, in \(\realkeys\) one can add an \(X\) on an inactive site, and in the two HZH families one can change a redundant bit of \(\theta\), which leaves the observable unchanged. Hence \(c_i>1\) for every key, and by \Cref{prop:pauli-attack} direct substitution followed by the shared-coin rule has score exactly \(1/2\).

\appendix
\crefalias{section}{appendix}
\crefalias{subsection}{appendix}
\section{The Constant-Size Calculation}
\label{app:local-calculation}

We specify the auxiliary states and reflections in \Cref{thm:attack} and verify the three moments in \cref{eq:aux-expectations}. Write \(\ket{x_a}=(\ket0+(-1)^a\ket1)/\sqrt2\), \(f(a,u)=u(a+1)\), and let \(a,b,u,v\) range over bits. Identify a label \(\ket{a,u}\) with \(\ket{2a+u}\) in dimension four. In the register orders \(\R,\D,\E\) and \(\S_i,\F_i,\H_i\), take:
\[
 \ket p\,=\,\frac12\sum_{a,u}\ket{x_a}\ket{f(a,u)}\ket{a,u}\,,\qquad
 \ket q\,=\,\frac12\sum_{b,v}\ket b\ket{b,v}\ket{f(b,v)}\,.
\]
The four summands of each state are orthogonal. To specify a matrix on \(\mathbb C^3\otimes\mathbb C^4\), order the basis \(\ket d\ket{b,v}\) first by \(b=0,1\), then by:
\[
 (d,v)\,=\,(0,0),(0,1),(1,0),(2,0),(1,1),(2,1)\,.
\]
For \(\sigma\in\{+1,-1\}\) and \(r=\sqrt6\), define:
\[
 U_\sigma\,=\,[\ie]\ \oplus\
 \frac14\begin{pmatrix}
 2\sigma&r&-\sigma r\\
 -\sigma r&3&\sigma\\
 -r&-\sigma&-3
 \end{pmatrix}
 \ \oplus\
 \begin{pmatrix}0&\sigma\\1&0\end{pmatrix}\,,
 \qquad
 M_\sigma\,=\,\begin{pmatrix}0&U_\sigma\\U_\sigma^\dagger&0\end{pmatrix}\,.
\]
The rows of the unscaled \(3\times3\) block are orthogonal with squared norm \(16\). Hence \(U_\sigma\) is unitary and \(M_\sigma\) is a reflection. Use \(M=M_{+1}\) and \(N=M_{-1}\), with the qutrit first in both cases.

To compute the moments, suppress the key index and group the registers as \((\R,\S),(\D,\F),(\H,\E)\). Then:
\[
 \ket p\otimes\ket q\,=\,\frac14\sum_{a,b}\ket{x_a,b}\ket{w_{ab}}\,,\qquad
 \ket{w_{ab}}\,=\,\sum_{u,v}
        \bigl(\ket{f(a,u)}\ket{b,v}\bigr)\otimes
        \bigl(\ket{f(b,v)}\ket{a,u}\bigr)\,.
\]
Write \(\bar a=1-a\), \(\bar b=1-b\), \(\alpha=(-1)^a\), and \(\gamma=(-1)^b\). The following table gives the required matrix elements, where the output labels come from the action of \(X_{\R}X_{\S},\ Z_{\R}Z_{\S}\) and \(X_{\R}X_{\S}Z_{\R}Z_{\S}\) on \(\ket{x_a,b}\):
\[
\begin{array}{c@{\qquad}c@{\qquad}c@{\qquad}c}
\toprule
 \text{Operator }O & (a',b') & \text{Pauli sign} &
     \bra{w_{a'b'}}O\ket{w_{ab}}\\
\midrule
 M\otimes\Id & (a,\bar b) & \alpha & 3\alpha/4-\ie\gamma\\
 \Id\otimes N & (\bar a,b) & \gamma & 3\gamma/4-\ie\alpha\\
 M\otimes N & (\bar a,\bar b) & -\alpha\gamma & -3\alpha\gamma\\
\bottomrule
\end{array}
\]
For \(M\otimes\Id\) and \(\Id\otimes N\), the untouched pair of registers forces equal input and output flags. In order \(00,01,10,11\) for \(uv\), the four contributions are \((-\ie\gamma,0,3\alpha/4,0)\) and \((-\ie\alpha,3\gamma/4,0,0)\), respectively. For \(M\otimes N\) both flags can change. Direct substitution gives the matrix below, with rows for output flag pairs and columns for input flag pairs in the same order:
\[
 -\alpha\gamma
 \begin{pmatrix}
 1&0&0&0\\
 0&1/8&3/8&0\\
 0&3/8&1/8&0\\
 0&0&0&1
 \end{pmatrix}\,.
\]
Multiply each row of the table by its Pauli sign, sum over \(a,b\), and divide by \(16\). The imaginary terms sum to zero. This gives \(\expect{D_i}_\xi=\expect{L_i}_\xi=3/16\) and \(\expect{D_iL_i}_\xi=3/4\). The script \texttt{verify\_counterexample.py} checks the matrix products in exact arithmetic.

The side registers \(\D,\E,\F,\H\) account for the whole advantage. Without them, \(M\) and \(N\) would be multiples of the identity, and \(D_i,L_i\) would be \(\pm X_{\R}X_{\S_i}\) and \(\pm Z_{\R}Z_{\S_i}\). The probability that both take the value \(+1\) would then be the overlap of the product state of \(\R\) and \(\S_i\) with a Bell state, which is at most \(1/2\). In each summand of \(\ket p\), the common qubit \(\R\) is an \(X\)-eigenstate whose label \(a\) is copied to Charlie's register \(\E\), and to Bob's register \(\D\) when \(u=1\). In each summand of \(\ket q\), the qubit \(\S_i\) is a \(Z\)-eigenstate whose label \(b\) is copied to Bob's register \(\F_i\), and to Charlie's register \(\H_i\) when \(v=1\). The reflections \(M\) on Bob's side registers and \(N\) on Charlie's side registers use this information to predict the \(X\)-parity and the \(Z\)-parity of \(\R\) and \(\S_i\), respectively.

\paragraph{Lean Verification.}
We give two ways of checking the calculation in Lean~4 \cite{dMU21}, using Mathlib \cite{Mat20}. The files are in the GitHub repository of \Cref{sec:code}. The file \texttt{Attack.lean} proves the intertwining and compression identities branch by branch, assuming the commutation relations of the registers. The file \texttt{Local.lean} checks the unitary blocks and contractions above in integer coordinates for \(\mathbb Z[\ie,\sqrt6]\).

The second proof computes the score directly. To relate it to \cref{eq:winning-projector}, let \(u_-,u_+\) be the parities of the selected labels before and after \(i\) in a ket label \(z\). Write \(e,f\in\bits\) for the exponents in \(B_i^e C_i^f\). The bra label is \(z'=z\oplus f e_i\). The ciphertext contributes the expectation of \((G^{z'})^\dagger G_i^e G^z\), and the flags contribute the entries of \(M^e\otimes N^f\). For the input bits \(a,b\) of the table, the remaining sign is:
\[
 (-1)^{z_i b+(z_i\oplus f)(b\oplus e)+e(a+u_-+z_i+u_+)+fu_+}\,.
\]
Indeed, \(P^z\) flips the \(X\)-basis label of \(\R\) once per selected key and contributes a phase on each \(\S_j\). The phases for \(j\ne i\) cancel between the bra and ket. Each unused triple contributes its squared norm, equal to one. The operator on the ciphertext reduces to \(\pm\Id\) or \(\pm G_i\), so only real expectations occur.

The file \texttt{Circuit.lean} implements this expansion. The theorem \texttt{seventeen\_over\_thirty\_two} in \texttt{Main.lean} proves that the resulting score, averaged over all \(2^K\) labels, is \(17/32\) for arbitrary \(K\), key \(i\) and sign \(s\). It assumes the reflection and anticommutation identities, \(s^2=1\), and the properties \(E(\Id)=1\), \(E(-A)=-E(A)\), \(E(G_i)=s\) of the input expectation. The identification of this expansion with the physical circuit, including the tensor allocation and the Born rule, is made here and in \Cref{sec:attack}.

\section{Exact Certificates for the Anticommuting Game}
\label{app:certs}

We use the notation of \Cref{sec:validity}. The operators \(b_i,c_i\) are reflections satisfying the cross relations \cref{eq:signed-word-relations}, \(W=\sum_i(b_i+c_i+b_ic_i)\), and \(H_K\) is defined in \cref{eq:HK}. No other relation is used.

\subsection{Finite Certificates}
\label{sec:finite-cert}

Let \(\mathcal R\) average over simultaneous permutations of the labels, exchange of \(b,c\), and taking adjoints as a real-linear map. For each pair \((N,\beta)\) used in \Cref{thm:validity}, the certificate consists of columns \(F_j\) of noncommutative polynomials, integers \(m_j\geq0\), and positive definite real symmetric matrices \(G_j\). The identity checked by \texttt{verify.py} is:
\begin{equation}
\label{eq:finite-sos}
 \frac{H_{N,\beta}}N\,=\,\mathcal R\left(\sum_j 2^{-m_j} F_j^\dagger G_j F_j\right)\,.
\end{equation}
A factorization \(G_j=L_j^\dagger L_j\) gives a sum of squares. Relabeling and exchange preserve squares, and adjoints fix each Hermitian square. For \(8\leq N\leq44\) we give one certificate for each \(N\). For larger \(N\), the following tables give the exact values of \(\beta\) and the intervals \([\lceil N\beta^2\rceil,N]\):
\begin{center}
\begin{tabular}{ccc}
\toprule
\(N\)&\(\beta\)&\(K\)\\
\midrule
51&0.9302396194&45--51\\
57&0.9544101321&52--57\\
61&0.9692259644&58--61\\
64&0.9797680155&62--64\\
65&0.9831841561&63--65\\
\bottomrule
\end{tabular}
\qquad
\begin{tabular}{ccc}
\toprule
\(N\)&\(\beta\)&\(K\)\\
\midrule
67&0.9898830825&66--67\\
68&0.9931690210&68\\
69&0.9964148446&69\\
70&0.9996221525&70\\
71&0.9969236808&71\\
\bottomrule
\end{tabular}
\qquad
\begin{tabular}{ccc}
\toprule
\(N\)&\(\beta\)&\(K\)\\
\midrule
72&0.9995609435&72\\
73&0.9991499011&73\\
74&0.9969011461&74\\
75&0.9998489156&75\\
76&0.9986956524&76\\
\bottomrule
\end{tabular}
\end{center}

\paragraph{Encoding the Polynomials.}
A positive integer \(i\) denotes \(b_i\) and \(-i\) denotes \(c_i\). A pattern \(w\) uses consecutive labels starting at \(1\). For each \(i\leq m\), choose the \(i\)-th label, called an anchor, from the pair \((i,i+m)\). Assign all other labels injectively to indices outside the chosen anchors. Sum over these assignments and the \(2^m\) choices of anchors with sign \((-1)^{\#\text{ second choices}}\). Denote the resulting polynomial by \(D_m(w)\). For instance, \(D_1(b_1c_2)=b_1\sum_{j\ne1}c_j-b_2\sum_{j\ne2}c_j\). A triple \([w,x,y]\) in an entry of \(F_j\) contributes \((x+y\sqrt N)D_{m_j}(w)\).

\paragraph{Finding the Certificates.}
One can search for \cref{eq:finite-sos} by semidefinite programming. The normalized-sum strategy is tight for every \(\beta\), so every square must annihilate a top eigenvector of \(\sum_i\Gamma_i\) when \(b_i=c_i=\Gamma_i\). We impose these linear constraints on the polynomials before looking for positive definite Gram matrices. For \(71\leq N\leq76\) we add selected words of length five to the words through length four. In particular, at \(N=76\) we use words involving only one family, such as \(b_1b_2b_1b_2b_1\), in addition to mixed words. We round the numerical coefficients and correct the residual by solving linear equations over \(\mathbb Q(\sqrt N)\). Only the resulting exact data are needed for verification.

\paragraph{Checking the Identities.}
Move the \(b\)'s to the left of the \(c\)'s using \cref{eq:signed-word-relations}, cancel adjacent equal letters, and identify words under \(\mathcal R\), keeping the sign. If a word is identified with its negative, its average vanishes. In \(2^{-m}\mathcal R(D_m(u)^\dagger D_m(v))\), fix the left anchor choices by symmetry. This cancels the prefactor \(2^{-m}\). For each right anchor choice, enumerate all coincidences of free labels with opposite anchors and with each other. If \(a\) anchor values occur and \(d\) fresh labels are introduced, the multiplicity is \((N-a)\cdots(N-a-d+1)\). The resulting coefficients are compared exactly in \(\mathbb Q(\sqrt N)\).

\paragraph{Checking Positivity.}
After clearing positive denominators, replace each entry of a symmetric matrix of order \(n\) by an integer within one unit, rounding symmetrically, and subtract \(n\Id\). The result is a lower bound in the positive semidefinite order, by the row-sum bound on the error. At each positive pivot form the Schur complement and repeat the rounding and subtraction. Positive lower pivots certify strict positivity of the original matrix. This test uses integer square roots and integer divisions only.

\subsection{Minimum Degree of the Sum-of-Squares Certificates}
\label{sec:degrees}

Let \(d(K)\) be the smallest \(d\) such that \(H_K=\sum_j f_j^\dagger f_j\) modulo the reflection identities and \cref{eq:signed-word-relations}, where each \(f_j\) has degree at most \(d\). We allow complex coefficients. The upper bounds in the table of \Cref{sec:validity} follow from the degrees in \cref{eq:finite-sos}. Indeed, compression in the proof of \Cref{thm:validity} preserves the degree bound by taking matrix elements of the \(f_j\)'s against an orthonormal basis of the added registers. The remaining multiple of \(K\Id-Q_K\) is a sum of linear squares.

For the converse, a constant polynomial cannot give \(H_K\). To exclude degree one for \(K\geq8\), take a small \(t>0\) and set \(x=\sqrt{(2+(K-2)t)/(2K)}\). Define a real functional \(\ell\) on words through length two by:
\[
 \ell(\Id)\,=\,1\,,\quad \ell(b_i)\,=\,\ell(c_i)\,=\,x\,,\quad
 \ell(b_i b_j)\,=\,\ell(c_i c_j)\,=\,t\ (i\ne j)\,,\quad
 \ell(b_ic_j)\,=\,\ell(c_jb_i)\,=\,(1-t)\delta_{ij}\,.
\]
In the moment matrix \((\ell(u^\dagger v))_{u,v}\) indexed by the identity and the letters, pass to \((b_i\pm c_i)/\sqrt2\) and take the Schur complement at the identity. The two blocks are \(2(1-t)(\Id-\mathbf1\mathbf1^{\mathsf T}/K)\) and \(t\mathbf1\mathbf1^{\mathsf T}\), both positive semidefinite. Yet \(\ell(W)-K=K(2x-t)\) equals \(2\sqrt K\) at zero and has positive derivative there for \(K\geq8\). Thus \(\ell(H_K)<0\) for small positive \(t\).

For higher degrees, \texttt{degrees.py} and \texttt{separate.py} check rational functionals with \(\ell(\Id)=1\) and \(\ell(H_K)<0\). The tested degrees are \(d=2\) for \(17\leq K\leq40\), \(d=3\) for \(41\leq K\leq70\), and \(d=4\) for \(71\leq K\leq76\). Extend the data by signed symmetry as above. Write \(M=(\ell(u^\dagger v))\) on all reduced words through degree \(d\). For \(0\leq m\leq d\) the scripts check positivity of the following matrices on all patterns through degree \(d\) using each anchor, up to renaming the free labels:
\[
 A_m(u,v)\,=\,2^{-m}\ell(D_m(u)^\dagger D_m(v))\,.
\]
We explain why these small tests suffice.

Suppose that \(M\) has a negative spectral subspace \(E\ne0\). Permuting the labels preserves \(E\). Choose the least \(m\) for which a nonzero \(v\in E\) is fixed by all permutations outside \([m]\). Projecting a basis word with nonzero projection onto \(E\) and relabeling gives \(m\leq d\). For \(m=0\), \(v\) belongs to the span of the \(D_0\)'s, a contradiction. For \(i\leq m\), averaging over permutations fixing \([m]\setminus\{i\}\) gives zero by minimality, so:
\[
 v+\sum_{j>m}(i\,j)v\,=\,0\,.
\]
Put \(\tau_i=(i\,\,i+m)\) and \(a_S=\langle v,\prod_{h\in S}\tau_h v\rangle\) for \(S\subseteq[m]\). For \(i\notin S\), take the inner product of the preceding identity with \(\prod_{h\in S}\tau_h v\). The \(|S|\) terms with \(j=m+h\), \(h\in S\), have absolute value at most \(\norm v^2\) each. All other terms in the sum are equal by symmetry. Hence:
\[
 |a_{S\cup\{i\}}|\,\leq\,\frac{|a_S|+|S|\norm v^2}{K-m-|S|}
 \,\leq\,\frac{d}{K-2d+1}\norm v^2\,.
\]
In all three ranges, \((2^d-1)d<K-2d+1\). Thus \(\prod_{i=1}^m(\Id-\tau_i)v\) has strictly positive inner product with \(v\). It is a nonzero vector in \(E\).

Finally, \(v\) is a combination of orbit sums with \([m]\) fixed. In each sum, remove by inclusion-exclusion the restrictions that free labels avoid unused anchors. The correction terms assign some free labels to those anchors. Each resulting sum avoids only the anchors actually used. If an anchor is missing, its transposition fixes that sum, so the alternating product kills it. Otherwise the product gives \(D_m(w)\). This places the nonzero vector in the tested span, contradicting \(A_m\succeq0\). Thus \(M\succeq0\), also for complex coefficients. This proves the claimed lower bounds on \(d(K)\). They concern only this presentation of the algebra. A separating functional at a fixed degree need not describe a physical strategy.

\subsection{A Certificate for the Limit}
\label{sec:limit-cert}

For any strategy, take the expectation functional averaged over simultaneous permutations and exchange of the parties, and take its real part. Denote the resulting real functional by \(\ell\). It is invariant under adjoint, satisfies \(\ell(f^\dagger f)\geq0\), and obeys \(|\ell(w)|\leq1\) for every word \(w\) because words are unitary. If \(p\) is the original strategy's success probability, then:
\begin{equation}
\label{eq:limit-objective}
 h\,:=\,4p-1\,=\,2\ell(c_1)+\ell(b_1c_1)\,.
\end{equation}

For \(r=0,\ldots,4\), the file \texttt{level4.json} gives a word list on labels \(1,\ldots,4\) and an integer matrix \(F_r\) with one row per word. Every word has length at most four and uses the designated labels \(1,\ldots,r\). For two words \(u,v\) from a list and a subset \(S\subseteq[r]\), let \(v^S\) keep the designated labels in \(S\) and replace all other labels by fresh distinct ones. Let \(v^{S,+}\) also keep the nondesignated labels. Repeated occurrences of a label are replaced consistently. Define the real symmetric matrices:
\[
 M_r(u,v)\,=\,\sum_{S\subseteq[r]}(-1)^{r-|S|}\ell(u^\dagger v^S)\,,\qquad
 N_r(u,v)\,=\,\sum_{S\subseteq[r]}(-1)^{r-|S|}\ell(u^\dagger v^{S,+})\,.
\]
Fresh labels are chosen distinct from all original labels. By permutation invariance only the coincidence pattern matters.

For \(K>8\) these matrices satisfy:
\begin{equation}
\label{eq:asymptotic-positivity}
 N_r\,\succeq\,0\,,\qquad M_r+\frac{4-r}{K-8}N_r\,\succeq\,0\,.
\end{equation}
To see this, assign two distinct keys to each of the \(r\) designated labels, with all \(2r\) keys different. For \(r<4\), partition the remaining keys into \(m=\lfloor(K-2r)/(4-r)\rfloor\) disjoint groups of size \(4-r\), discarding any remainder. In a group \(g\), assign the nondesignated labels bijectively to the group's keys. Let \(u(g,\epsilon)\) be the word using this assignment and the designated keys chosen by \(\epsilon\in\bits^r\). Set:
\[
 f_{u,g}\,=\,2^{-r/2}\sum_{\epsilon\in\bits^r}(-1)^{|\epsilon|}u(g,\epsilon)\,.
\]
The entries \(\ell(f_{u,g}^\dagger f_{v,g'})\) equal \(N_r(u,v)\) for \(g=g'\) and \(M_r(u,v)\) otherwise. Indeed, every set \(S\) of matching choices among the designated labels occurs \(2^r\) times, each time with sign \((-1)^{r-|S|}\). Using one group gives \(N_r\succeq0\) and averaging over all groups gives \(m^{-1}N_r+(1-m^{-1})M_r\succeq0\). Since \(m-1\geq(K-8)/(4-r)\), this proves \cref{eq:asymptotic-positivity}. When \(r=4\), there are no nondesignated labels. The same signed sum gives \(N_4=M_4\succeq0\).

Write \(\Phi_r(Q)=\Tr(F_r^{\mathsf T}QF_r)\) and \(D=10^{28}\). The verifier \texttt{verify\_limit.py} expands the quadratic forms and reduces the words to signed orbits using \cref{eq:signed-word-relations}. This gives:
\begin{align*}
 \sum_{r=0}^4\Phi_r(M_r)&\,=\,C-Dh+\sum_w R_w\ell(w)\,,&
 \sum_{r=0}^4(4-r)\Phi_r(N_r)&\,=\,\sum_w T_w\ell(w)\,,\\
 C&\,=\,11751754749371893810873253516\,,&
 \sum_w |R_w|&\,=\,182844609465654836467\,.
\end{align*}
The first residual sum is over nonconstant orbit representatives. The second sum can include the identity and satisfies:
\[
 \frac{\sum_w|T_w|}{4D}
   \,=\,\frac{1202274370806116391842472310111}{10^{28}}\,<\,121\,.
\]
By \cref{eq:asymptotic-positivity}, the first quadratic form sum plus \(1/(K-8)\) times the second is nonnegative. Substituting \cref{eq:limit-objective} and using \(|\ell(w)|\leq1\) gives the finite-\(K\) bound underlying \cref{eq:limit-interval}:
\[
 p_K\,\leq\,\frac{D+C+\sum_w |R_w|}{4D}+\frac{121}{K-8}\,,
 \qquad K\,>\,8\,.
\]

\section{The Attack for \texorpdfstring{\(205\leq K\leq256\)}{205 to 256 Keys}}
\label{app:collective}

We give the construction and the error estimates used in \Cref{thm:finiteattack}. The calculation involves at most three auxiliary registers of dimension \(80\) at a time. The key point is that the measurements may depend on many registers even though the state has a particularly simple form.

\subsection{The State and the Two Measurements}

Write \(d=8\), \(r=5\), \(m=dr=40\). Each auxiliary register has dimension \(2m\). Label the common register \(0\) by \((a,j,u)\) and register \(i\in[K]\) by \((b_i,h_i,v_i)\), with \(a,b_i\) bits, \(j,h_i\in[d]\) and \(u,v_i\in[r]\). Let \(p,q\) be unit vectors and \(R\) a two-register vector such that \((\Id\otimes\bra q)R=0\). Use the unnormalized vector:
\begin{equation}\label{eq:finite-vector}
 \eta\,=\,p\otimes q^{\otimes K}+\frac1K\sum_{i=1}^K R_{0i}\otimes q^{\otimes(K-1)}\,,
 \qquad D_0\,:=\,\norm\eta^2\,=\,1+\norm R^2/K\,.
\end{equation}
In each summand put \(q\) on the unlisted registers in their original order. Distinct summands are orthogonal. The Pirate coherently copies \(a\) to \(a'\) by \(\ket a\mapsto\ket{a,a}\) and normalizes the state. Bob gets \(a,j\) and all \(b_i,v_i\). Charlie gets \(a',u\) and all \(h_i\).

Fix the queried key \(i\) and abbreviate \(b=b_i\). Bob's active side register is \((j,v_i)\) and Charlie's is \((h_i,u)\), each of dimension \(m\). We call the other \(N=K-1\) key registers spectators. On the active side register and one spectator define two skew-Hermitian operators as follows:
\begin{itemize}[nosep]
 \item \(H\) acts on Bob's side and \(v_k\), controlled by the spectator bit \(b_k\). It has two blocks of order \(mr\).
 \item \(L\) acts on Charlie's side and \(h_k\). It has order \(md\).
\end{itemize}
All spectator indices \(k\) here differ from \(i\). Write \(H_k,L_k\) for the corresponding operators and put:
\[
 A_B\,=\,\frac{19}{25K}\sum_{k\ne i}H_k\,,\qquad
 A_C\,=\,\frac{19}{25K}\sum_{k\ne i}L_k\,.
\]
They commute, since the two players act on disjoint registers. For two \(m\times m\) unitaries \(U,V\), define block diagonal unitaries:
\[
 T_B\,=\,\operatorname{diag}(U^\dagger,e^{A_B})_b\,,\qquad
 T_C\,=\,\operatorname{diag}(\overline V,e^{A_C})_{a'}\,.
\]
The bar denotes entrywise conjugation. Use \cref{eq:general-score} with:
\[
 P_i\,=\,X_a Z_b\,,\qquad D_i\,=\,Z_a T_B^\dagger X_b T_B\,,\qquad
 N_i\,=\,T_C^\dagger X_{a'}T_C\,.
\]
These are local reflections. In particular, Bob's unitary commutes with every \(Z_{b_k}\), including the control \(Z_b\). Thus commuting \(D_i\) past \(P_k\) gives one minus sign on \(a\) and one more precisely when \(k=i\). The \(P_k\)'s commute. This verifies all hypotheses of \cref{eq:general-score}. Copying the common bit is important here, since it lets Charlie flip his copy without accessing Bob's register.

\subsection{Reducing the Score to Four Vectors}

Identify \(\ket{a,a}\) with \(\ket a\) on the copied subspace. The operator \(P_iN_i\) preserves this subspace because it flips both copies. Conjugating \(D_i,P_iN_i\) by \(T_BT_C\) now gives \(Z_aX_b,Z_bX_a\). Their common \(+1\)-eigenspace on \(a,b\) is spanned by \((\ket{00}+\ket{01}+\ket{10}-\ket{11})/2\).

For a vector \(x\) on registers \(0,i\), arrange the amplitudes in four matrices:
\[
 x_{ab}[(j,v),(h,u)]\,=\,x[(a,j,u),(b,h,v)]\,.
\]
Identify matrices with vectors, with the Frobenius inner product. Define four linear maps, in order \(00,01,10,11\), by:
\[
 (F_{00}x,F_{01}x,F_{10}x,F_{11}x)
   \,=\,(U^\dagger x_{00}V^\dagger,\ x_{01}V^\dagger,\ U^\dagger x_{10},\ -x_{11})\,.
\]
Right multiplication by \(V^\dagger\) implements \(\overline V\) on the column register. For \(t=(a_t,b_t)\) put:
\[
 X_t\,=\,F_t(p\otimes q+R/K)\,,\qquad
 Y_t\,=\,(\Id_k\otimes F_t)(R_{0k}\otimes q_i)\,,\quad k\,\ne\,i\,.
\]
Here the spectator is placed first, and \((\bra q\otimes\Id)Y_t=0\). Write \(Y_t^{(k)}\) for its insertion at \(k\) with all other spectators in state \(q\). Projecting onto the common eigenvector gives the exact success probability:
\begin{equation}\label{eq:collective-score}
 p_{\rm win}\,=\,\frac1{4D_0}\left\|\sum_t e^{b_t A_B+a_t A_C} w_t\right\|^2\,,\qquad
 w_t\,=\,q^{\otimes N}\otimes X_t+\frac1K\sum_{k\ne i}Y_t^{(k)}\,.
\end{equation}
By permutation symmetry this is the same for every key.

\subsection{Controlling the Exponentials}

We take \(H,L\) centered, meaning that \(\langle q|H|q\rangle=\langle q|L|q\rangle=0\) on contracting the spectator. For each of the six pairs \(s<t\) in the order above put:
\[
 A\,=\,\tfrac{19}{25}\big((b_t-b_s)H+(a_t-a_s)L\big)\,,\qquad
 T\,=\,K^{-1}\sum_{k\ne i}A_k\,.
\]
The corresponding cross term in the squared norm is \(2\ReOp\langle w_s,e^T w_t\rangle\). Let \(a_0,u_0\) bound \(\opnorm A\) and \(\opnorm{A(\ket q\otimes\Id)}\), respectively. By the checks below, we may take:
\[
 (a_0,u_0)\,=\,\tfrac{19}{25}\big(|b_t-b_s|+|a_t-a_s|\big)(4,0.735)\,.
\]
For \(j=s,t\) define:
\[
 z_j\,=\,(\bra q\otimes\Id)AY_j\,,\qquad
 l_j\,=\,A(q\otimes X_j)+\frac{AY_j-q\otimes z_j}{K}\,,\qquad f\,=\,\frac{N}{K^2}\,.
\]
Decompose spectator space according to the number of factors in \(q^\perp\). We call this number the level. The level-zero component of \(Tw_j\) is \(f z_j\) with all spectators in state \(q\), and its level-one component is \(K^{-1}\sum_k l_j^{(k)}\). Indeed, acting on the distinguished spectator of \(Y_j^{(k)}\) yields its contraction and the orthogonal remainder. Acting on any other spectator creates a second factor in \(q^\perp\). Thus upper bounds on the three component norms are:
\[
 d_{j,0}\,=\,f\norm{z_j}\,,\qquad
 d_{j,1}\,=\,\frac{\sqrt N}K\norm{l_j}\,,\qquad
 d_{j,2}\,=\,\frac{\sqrt{2N(N-1)}}{K^2}u_0\norm{Y_j}\,.
\]
For the last bound, each unordered pair of spectators receives two contributions, and different pairs are orthogonal.

More generally, on level \(h\) the raising part of \(KT\) has norm at most \(\sqrt{(h+1)(N-h)}u_0\). For each output set of \(h+1\) spectators, apply Cauchy--Schwarz to its \(h+1\) predecessors and count each input set \(N-h\) times. The lowering bound follows by taking adjoints, and the level-preserving part has norm at most \(ha_0\) by centering. Consequently, with \(d_j=(d_{j,0},d_{j,1},d_{j,2})^{\mathsf T}\), we have:
\[
 \norm{Tw_j}\,\leq\,U_j\,:=\,\norm{d_j}_2\,,\qquad
 \norm{T^2w_j}\,\leq\,V_j\,:=\,\frac1K
 \left\|\begin{pmatrix}
 0&\sqrt N u_0&0\\
 \sqrt N u_0&a_0&\sqrt{2(N-1)}u_0\\
 0&\sqrt{2(N-1)}u_0&2a_0\\
 0&0&\sqrt{3(N-2)}u_0
 \end{pmatrix}d_j\right\|_2\,.
\]
Since \(T^\dagger=-T\), the quadratic term uses \(\langle w_s,T^2w_t\rangle=-\langle Tw_s,Tw_t\rangle\). In the integral remainder after order two, move one or two of the three factors of \(T\) to the left and use unitarity of \(e^{xT}\). Including the factor two in the cross term, the error is at most \(\min(U_sV_t,U_tV_s)/3\). Writing \((x,y)=\ReOp\langle x,y\rangle\), we obtain:
\begin{align*}
 4D_0p_{\rm win}&\,\geq\,\left\|\sum_t X_t\right\|^2+f\left\|\sum_t Y_t\right\|^2
       +\sum_{s<t}g_{st}\,,\\
 g_{st}&\,=\,2f\big((X_s,z_t)+(Y_s,l_t)\big)-f^2(z_s,z_t)-f(l_s,l_t)\\
 &\hspace{12mm}{}-d_{s,2}d_{t,2}-\tfrac13\min(U_sV_t,U_tV_s)\,.
\end{align*}
The quantities in \(g_{st}\) are computed separately for each pair.

\subsection{Exact Data and Rounding Bounds}

The file \texttt{collective/inputs.npz} stores real and imaginary parts as signed integers in units of \(1/D\), \(D=2^{48}\), in the register orders above. The exact strategy is specified by the following operations on the stored arrays:
\begin{enumerate}[nosep]
 \item Normalize \(p,q\). Replace \(U,V\) by their unitary polar factors.
 \item Project the second factor of \(R\) onto \(q^\perp\).
 \item For each stored skew-Hermitian generator \(J=H,L\), subtract \(\langle q|J|q\rangle\) tensored with the spectator identity. This preserves skew-Hermiticity and the local block structure.
\end{enumerate}
The script \texttt{verify\_collective.py} encloses every array in a Frobenius ball. Normalizing \(x\) changes it by at most \(|\norm x^2-1|\). The distance from a square matrix \(W\) to its unitary polar factor is at most \(\norm{W^\dagger W-\Id}_F\), by applying \(|\sigma-1|\leq|\sigma^2-1|\) to each singular value. The verifier checks this last bound is less than one. The error for projecting \(R\) is exactly the norm of its contraction with \(\bra q\).

For centers \(X,Y\) and radii \(e_X,e_Y\), multiplication contributes at most \(e_X\norm Y_F+e_Y\norm X_F+e_Xe_Y\) in addition to rounding. Rounding each real and imaginary coordinate to the nearest grid point adds at most \(\sqrt n/D\) for \(n\) complex entries. The integer kernel accumulates products before rounding. For each centered local block \(J\), the verifier checks \(\norm{J^\dagger J}_F\leq16\). It also checks \(\langle q|J^\dagger J|q\rangle\preceq0.735^2\Id\) for each whole generator, using the real symmetric representation and the lower Schur complement test of \Cref{sec:finite-cert}.

For each integer \(205\leq K\leq256\), the resulting rational lower bound \(p\) satisfies \(K(4p-2)-2\sqrt K>9/1000\), rounding the square root upwards. For example, at \(K=205\) the four contributions to this difference, rounded down, give:
\[
 -0.078770+0.119590-0.022099-0.009575\,>\,0.009\,.
\]
They come respectively from the unrotated strategy, the linear and retained quadratic terms together, the omitted level-two inner products, and the Taylor remainders. In particular, \(p>0.5349326\) at \(K=205\).

\section{Proof of the Commutation-Matrix Bound}
\label{app:spectral-bound}

We reproduce the argument of \cite[Thms.~5.1 and 6.2]{Rag26} for the MoE formulation. Let \(A_i\) denote the referee's reflections and \(B_i,C_i\) the receivers' reflections. Set:
\begin{gather*}
 P\,=\,M^{-1}\sum_i A_iB_i\,,\qquad Q\,=\,M^{-1}\sum_i A_iC_i\,,\qquad E\,=\,M^{-1}\sum_i B_iC_i\,,\\
 D\,=\,(\Id-E)/2\,,\qquad S_\pm\,=\,(P\pm Q)/2\,.
\end{gather*}
By \cref{eq:moe-winning}, the winning operator is \(\Id/2+(S_+-D)/2\). For each key the three reflections commute, and on their joint sign eigenspaces \(1-bc\geq |a(b-c)|\). Therefore \(D\succeq \pm S_-\).

Let \(\epsilon=\opnorm{S}/M\), where \(S\) is the commutation matrix of the \(A_i\)'s. Every term in \(E^\ell\) is a product \(UV\) of two local unitaries, one on Bob's register and one on Charlie's. The signed commutation relations give:
\[
 PUVQ\,=\,M^{-2}\sum_{i,j}S_{ji}\,(A_jVC_j)(A_iB_iU)\,.
\]
This factors as a block row, \(S\otimes\Id\), and a block column, scaled by \(M^{-2}\). The row and column each have norm \(\sqrt M\), since their blocks are unitary. By averaging, \(\opnorm{PE^\ell Q}\leq\epsilon\) for every \(\ell\geq0\). Put \(\delta=\sqrt\epsilon\) and \(R=D+\delta\Id\). The geometric expansion of \(R^{-1}=2((1+2\delta)\Id-E)^{-1}\), using \(\opnorm{E}\leq1\), gives:
\[
 \opnorm{PR^{-1}Q}\,\leq\,\frac{\epsilon}{\delta}\,=\,\delta\,.
\]

The block matrix with diagonal blocks \(D,D\) and off-diagonal blocks \(S_-\) is positive semidefinite by \(D\succeq\pm S_-\). Increasing its second diagonal block to \(R\) and taking a Schur complement yields \(S_- R^{-1}S_-\preceq D\). Hence:
\[
 S_+R^{-1}S_+
 \,=\,S_-R^{-1}S_-+\ReOp(PR^{-1}Q)
 \,\preceq\,D+\delta\Id\,=\,R\,,
\]
where \(\ReOp(Z)=(Z+Z^\dagger)/2\). Thus the square of \(R^{-1/2}S_+R^{-1/2}\) is bounded by the identity, which implies \(S_+\preceq R\). The resulting bound on the winning operator is \(\Id/2+\delta\Id/2\), proving \cref{eq:spectral}.

\end{document}